\documentclass[preprint]{iucr}
\journalcode{J}
\usepackage{amsmath}
\usepackage{amsthm}
\usepackage{mathrsfs}
\usepackage{xcolor}
\usepackage{bm}
\usepackage[normalem]{ulem}
\usepackage{hyperref}
\usepackage{lineno}
\usepackage{soul}
\usepackage{siunitx}
\usepackage[version=4]{mhchem}

\renewcommand{\vec}[1]{\boldsymbol{#1}}

\DeclareMathOperator{\Cov}{Cov}

\journalcode{J}

\begin{document}

\nolinenumbers

\title{Tuning Strain Resolution in Dark-Field X-ray Microscopy with a Back Focal Plane Aperture}

\author[a,b]{S.}{Staeck}
\author[c]{N.A.}{Henningsson}
\author[a]{A.A.W.}{Cretton}
\author[c]{F.}{Frankus}
\author[c]{M.}{La Bella}
\author[a]{A.}{Gayoso Padula}
\author[b]{T.}{Dufrane}
\author[b]{M.}{Sarkis}
\author[b]{A.}{Shukla}
\author[c]{G.}{Winther}
\author[b]{C.}{Detlefs}
\author[b]{C.}{Yildirim}
\cauthor[a]{H.F.}{Poulsen}{hfpo@dtu.dk}

\aff[a]{Physics Department, Technical University of Denmark, 2800 \city{Kgs Lyngby}, \country{Denmark}} 
\aff[b]{European Synchrotron Radiation Facility, 38043 \city{Grenoble}, \country{France}}
\aff[c]{Department of Civil and Mechanical Engineering, Technical University of Denmark, 2800 \city{Kgs Lyngby}, \country{Denmark}}

\date{\today}

\maketitle


\begin{abstract}
Dark-field X-ray microscopy (DFXM) maps lattice distortion within bulk crystals, but the numerical aperture of the objective limits strain discrimination in two directions of reciprocal space. We experimentally characterize how an adjustable aperture in the back focal plane of a CRL based objective controls the axial strain resolution and accuracy and quantify the accompanying change in spatial resolution. Energy--rocking scans of an annealed aluminium grain at \qty{17}{\keV} show a 2.4-fold improvement in effective axial strain resolution at a \SI{70}{\micro \metre} gap with little additional spatial broadening. A \SI{20}{\micro \metre} gap reduces the axial profile
FWHM from \num{1.9e-3} with the open objective to \num{3.7e-4}, with a spatial resolution of approximately \SI{0.6}{\micro \metre} FWHM. Narrower gaps also reduce the spread of local
mean-strain estimates at comparable total exposure, with an improvement persisting after matching the spatial resolution. Within a nominally uniform region, the smallest spread is
$3.2\times10^{-5}$ FWHM at approximately \SI{1.3}{\micro \metre} spatial resolution. The
aperture-dominated trade-off is described to first order by the Fourier uncertainty relation, with a spatial--reciprocal-space resolution product independent of focal length for a fixed pupil shape. Refractive objectives, multilayer Laue lenses and Fresnel
zone plates therefore share this constraint, although improved optical quality can reduce additional broadening. These findings guide aperture selection, clarify constraints on dislocation contrast and motivate DFXM modalities based on complementary measurements.
\end{abstract}


\section{Introduction}

Dark-field X-ray microscopy (DFXM) enables spatially resolved studies of microstructure, lattice orientation and strain within bulk crystalline materials \cite{Simons2015,Poulsen2017}. An X-ray objective placed in a diffracted beam forms a magnified image of a selected grain or domain, while angular or energy scans provide a local diffraction profile for each voxel. Depending on the scan direction and measurement geometry, the centre, width and shape of a profile reflect contributions from lattice orientation, lattice strain and their variations within the sampled volume \cite{Poulsen2021}. Quantitative interpretation therefore requires characterization of the instrumental response in both real and reciprocal space. In conventional DFXM, the reciprocal-space response is strongly anisotropic, with the angular acceptance of the objective contributing broad responses in two directions. This limits the discrimination of nearby orientation or strain states and can obscure features of local diffraction profiles.

An adjustable aperture in the back focal plane (BFP) of the objective provides a means of controlling this angular acceptance. For a fixed photon energy, position in the BFP is related to the outgoing scattering angle, allowing an aperture to select a region of reciprocal space without changing the objective. Such selection is a familiar operation in transmission electron microscopy, where objective apertures are used to isolate diffraction contributions and reveal crystallographic domains and defects \cite{Williams1996,Reimer1997}. Related BFP operations are established in transmission X-ray microscopy, including phase-contrast imaging \cite{schneider1998cryo,schmahl1994phase,andrews2010transmission,Bosak2010,Ershov2013,Falch2016}. In DFXM, reducing the aperture gap offers finer angular selection, but also changes the transmitted intensity and introduces diffraction broadening in the conjugate image direction. Aperture selection therefore couples reciprocal-space discrimination, spatial resolution and photon statistics.

The basis for BFP operation in DFXM has been established in earlier work. High-resolution reciprocal-space mapping was demonstrated using a detector in the BFP of a compound refractive lens (CRL) objective, and the use of an aperture in this plane to improve strain discrimination was proposed \cite{Poulsen2018}. The associated spatial broadening was analysed using geometrical and wave optics \cite{Poulsen2018,Pedersen2018c}. Subsequently, local reciprocal-space mapping around a dislocation in a \ce{BiFeO_3} thin film was demonstrated by translating a fixed-width aperture and combining overlapping measurements through a difference procedure \cite{Jakobsen2019}. These studies provide the foundation for treating aperture width and position as adjustable measurement parameters in DFXM.

Without an aperture, the angular resolution along the scattering direction is limited by the numerical aperture of the objective and is typically much coarser than that along the rocking direction. Narrowing a BFP aperture reduces this acceptance and sharpens the axial strain response. But it also reduces the effective numerical aperture, broadens the point-spread function in the corresponding image direction and lowers the detected intensity. Reciprocal-space resolution is therefore gained at the expense of real-space resolution and signal. Practical use of this flexibility requires an experimental assessment of the information gained at different aperture settings. Two objectives are particularly relevant: improving the precision of local mean-strain measurements and resolving the width or shape of local diffraction profiles. A narrower response can improve the determination of a profile centre, but the benefit depends on the detected signal and the acquisition time. Comparisons of local peak positions must also account for changes in spatial averaging, which can reduce their apparent variation across a specimen. The preferred aperture may therefore differ between measurements of mean strain and measurements intended to resolve local profile broadening or asymmetry. Establishing useful operating conditions requires joint characterization of the axial response, peak position estimates and spatial resolution.

Here, we systematically vary the gap of an aperture in the BFP of a CRL objective and characterize its effect on DFXM measurements of an annealed aluminium grain at \SI{17}{keV}. Energy scans, integrated over the rocking angle, provide local axial strain profiles while the objective and the detector remain fixed. Using the grain as a nominally uniform reference for mean strain, we examine the aperture dependence of the measured axial response, the widths of individual voxel profiles and the distribution of their centres of mass. The datasets were acquired with approximately equal total exposure times, and comparisons after spatial smoothing are used to assess the influence of spatial averaging on the centroid distributions. Together with estimates of the accompanying spatial broadening, these measurements identify practical operating regimes for BFP selection and provide an experimental basis for choosing aperture conditions for strain mapping and local diffraction-profile analysis.

\section{Methodology}\label{sec:methodology}

We use the DFXM geometry and reciprocal-space formalism described in \citeasnoun{Poulsen2017} and \citeasnoun{Poulsen2021}. The following section describes how the BFP aperture gap controls reciprocal-space acceptance and spatial resolution, and how energy scans are used to acquire local axial strain profiles.

\begin{figure}
\begin{center}
\includegraphics[width=1\linewidth]{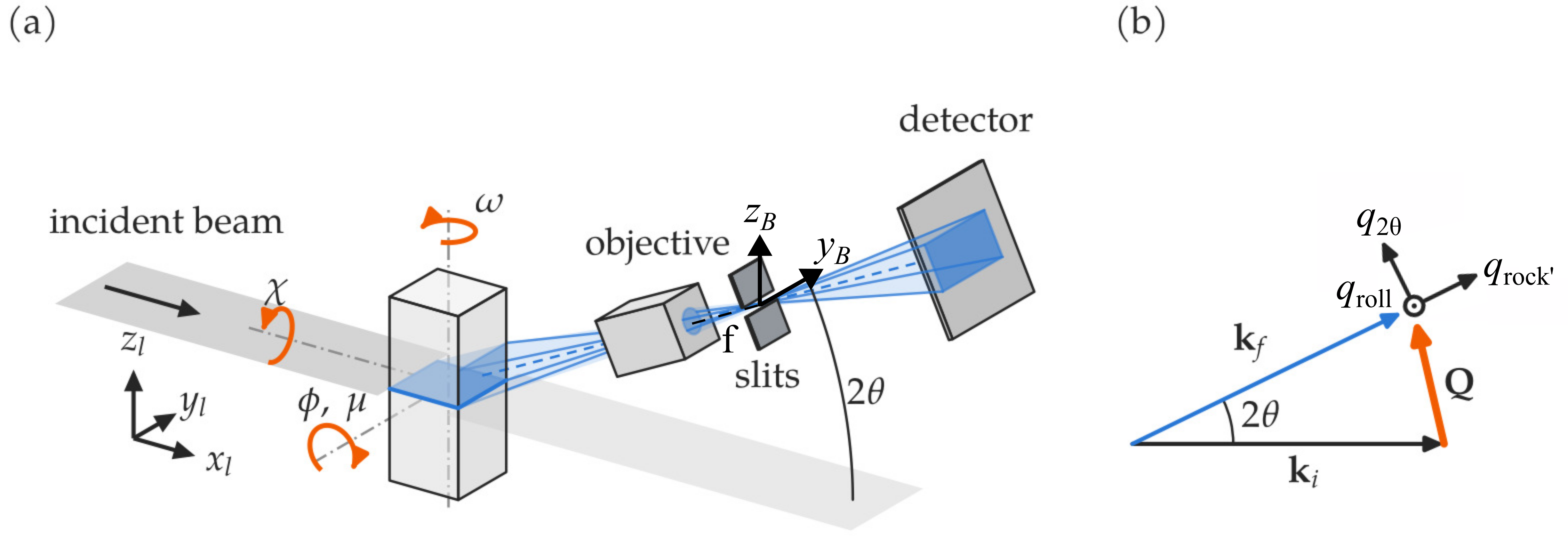}
\caption{(a) Setup schematic with a condensed beam, sample, objective, BFP aperture and the detector. The laboratory coordination system is given as well as the motor axes. The BFP aperture is located at the focal distance $f_N$ from the CRL exit plane and with the BFP coordinates $y_B$ and $z_B$. (b) The reciprocal space coordinate system in the image coordinate system withe incoming wave vector $\textbf{k}_i$ and diffracted wave vector $\textbf{k}_f$.}
\label{fig:BFP_setup}
\end{center}
\end{figure}

A setup schematic with all motor axes and the laboratory coordinate system is shown in Fig.~\ref{fig:BFP_setup} (a).

The CRL objective is assumed to comprise $N$ identical lenslets with refractive index decrement $\delta$, radius of curvature at the apex $R$, and centre-to-centre spacing $T$. The focal length of one lenslet is $f=R/(2\delta)$, and we introduce $\varphi=(T/f)^{1/2}$. In the thick-lens description, the back focal distance is $f_N=f\varphi\cot(N\varphi)$, measured from the exit of the CRL \cite{Poulsen2018}. The BFP is perpendicular to the objective axis at this distance. Its horizontal and vertical coordinates are denoted by $y_B$ and $z_B$, respectively.

\subsection{Reciprocal-space selection and spatial resolution}

Let $\mathbf{Q}_0$ denote the reference diffraction vector of the selected reflection, and define the normalised reciprocal-space displacement as $\mathbf q=\Delta\mathbf Q/|\mathbf Q_0|$. For the vertical scattering geometry considered here, we express this displacement in the imaging coordinates $(q_{\rm rock'},q_{\rm roll},q_{2\theta})$. The $q_{\rm rock'}$ direction is parallel to the optical axis of the objective, $q_{\rm roll}$ is perpendicular to the scattering plane, and $q_{2\theta}$ lies within that plane and perpendicular to the optical axis. These coordinates generally contain contributions from both lattice rotation and lattice strain \cite{Poulsen2021}. This coordinate system is illustrated in Fig.~\ref{fig:BFP_setup} (b).
Analytic expressions for the effect of photon energy band width, incident beam divergence and the numerical aperture of the objective lens on the resolution can be obtained from equations 56, 59, 70 and 71 in \citeasnoun{Poulsen2017}.

For monochromatic illumination, the paraxial relationships between BFP position and reciprocal-space coordinates are \cite{Poulsen2018}
\begin{equation}
q_{\rm roll}=\frac{\cos(N\varphi)}{2\sin(\theta)\, f_N}\,y_B,
\label{eq-BFP_roll}
\end{equation}
and
\begin{equation}
q_{2\theta}=\frac{\cos(N\varphi)}{2\sin(\theta)\, f_N}\,z_B,
\label{eq-BFP_2theta}
\end{equation}
where $2\theta$ is the scattering angle. The combination $F=f_N/\cos(N\varphi)$ defines the angular-to-position scaling length. A slit with a full vertical gap $D$ therefore selects a geometrical interval $\Delta q_{\rm ap}=D/(2\sin(\theta)\,F)$ along $q_{2\theta}$. A horizontal restriction similarly selects an interval along $q_{\rm roll}$. Translating the aperture changes the centre of the selected region, while changing its gap changes the accepted range.

\begin{figure}
    \begin{center}
    \includegraphics[width=0.6\linewidth]{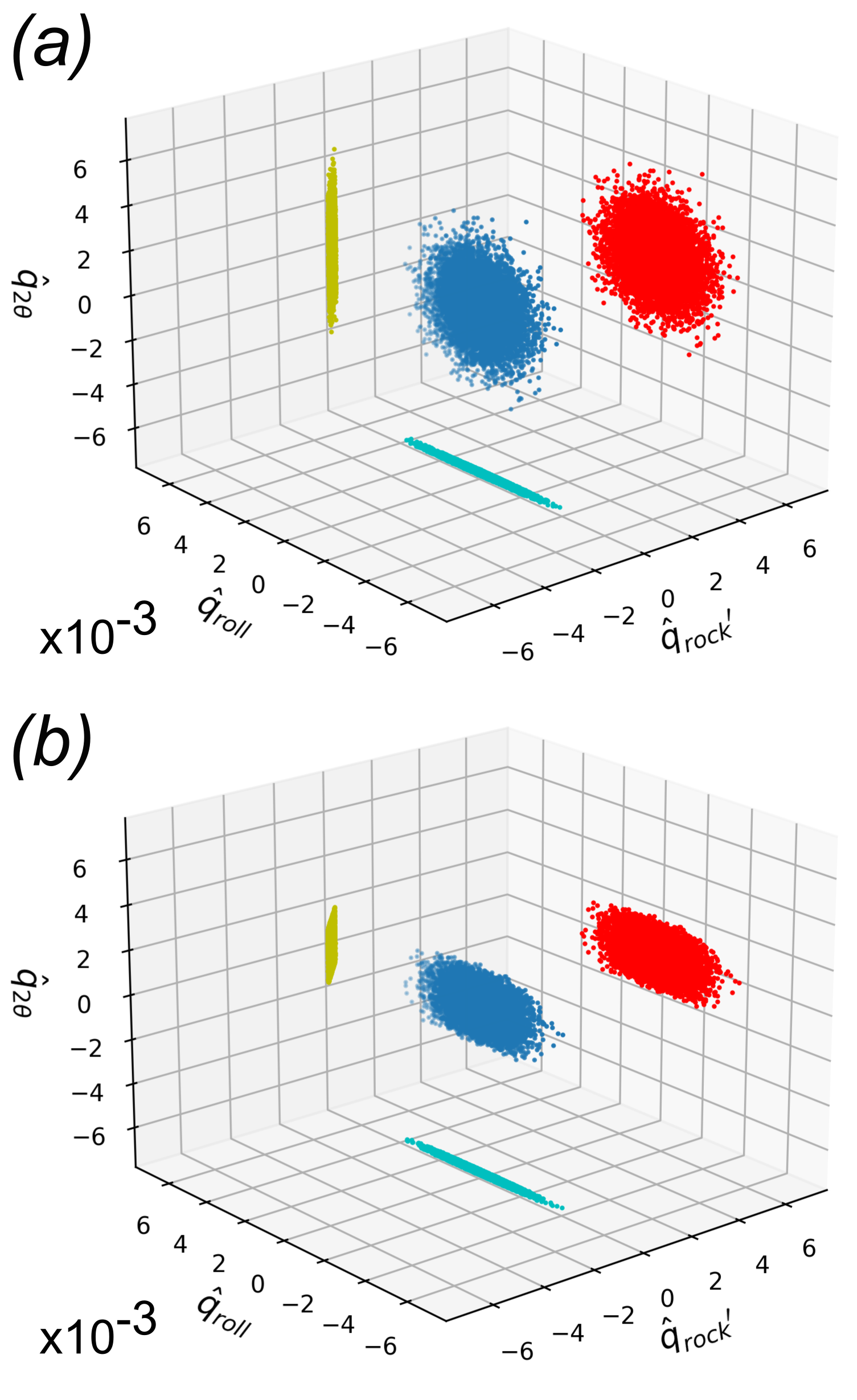}
    \caption{Monte-Carlo ray-tracing simulation of the reciprocal space resolution expressed in $(q_{\rm rock'},q_{\rm roll},q_{2\theta})$ coordinates. Resolution functions for a monochromatic and parallel incident beam at 17 keV. (a) Without any absorbing elements in the BFP. (b) With a \SI{100}{\micro \metre} aperture into the BFP, constraining the resolution function in the $q_{2\theta}$ direction. In both cases, the dark blue point cloud represents the 3D distribution associated with 5000 launched rays, while the green, red and cyan distributions are projections onto 2D planes.}
    \label{BFP_apertures}
    \end{center}
\end{figure}

Fig.~\ref{BFP_apertures} illustrates this selection using Monte-Carlo ray-tracing based on the formalism of \citeasnoun{Poulsen2021}. The calculated response without a BFP aperture has the shape of a disk with the cylinder axis parallel to the optical axis of the objective. The width (FWHM) along $q_{\rm rock'}$ is $\approx10^{-4}$, while the radius of the disk is approximately 20 times larger, defined by the NA of the objective. This highly anisotropic function implies that the contrast is very different in the three directions. For characterization of strains, high resolution is only available in the rocking direction. High strain resolution imaging on one orthogonal strain component is available if one can rotate the sample around the diffraction vector by \SI{90}{\degree}. High angular resolution in the third direction, along $2\theta$, is not possible without remounting of the sample.

Introducing a slit with a vertical gap restricts the response along $q_{2\theta}$, while leaving the acceptance along $q_{\rm roll}$ largely unchanged, cf.\ Fig.~\ref{BFP_apertures} b). The present experiments investigate this vertical-gap configuration. The aperture-selected interval is one contribution to the measured reciprocal-space response, which also depends on the illumination and specimen.

Restricting the BFP also affects the spatial resolution. For an aberration-free CRL with Gaussian angular intensity acceptance of r.m.s. width $\sigma_a$, the object-plane point-spread function has the r.m.s. width \cite{Pedersen2018c}
\begin{equation}
\sigma_{\rm CRL}=\frac{\lambda}{4\pi\sigma_a},
\label{eq-sigma_CRL}
\end{equation}
where $\lambda$ is the X-ray wavelength and $\sigma_a$ is expressed in radians. This is the ideal objective contribution; in practice aberrations give a larger spatial width.

For a slit of full width $D$ in the BFP, the Gaussian-equivalent width associated with aperture diffraction is \cite{Pedersen2018c}
\begin{equation}
\sigma_{\rm slit}=\frac{0.365\,\lambda f_N}{D\cos(N\varphi)}.
\label{eg-sigma_slit}
\end{equation}
The spatial widths in Eqs.~\ref{eq-sigma_CRL} and \ref{eg-sigma_slit} are referred to the object plane perpendicular to the objective axis.

An approximate analytical estimate combines the two contributions in quadrature, $\sigma_{\rm tot}\simeq(\sigma_{\rm CRL}^2+\sigma_{\rm slit}^2)^{1/2}$. Wave-optical calculations show that this estimate approaches the calculated width when either contribution dominates, but overestimates it in the crossover region \cite{Pedersen2018c}. These expressions nevertheless identify the relevant regimes: a sufficiently wide aperture introduces little additional spatial broadening, whereas a narrow aperture gives a spatial contribution that increases approximately as $1/D$. The experimental baseline and the additional broadening introduced by the aperture are assessed separately below.

\subsection{Energy scanning and local axial strain profiles}

A longitudinal reciprocal-space scan can be implemented by coordinated angular scans of the specimen and the diffracted-beam optics. In DFXM, changing the scattering angle requires coordinated motion of the objective and detector. Here, the longitudinal coordinate is instead sampled by changing the photon energy while keeping the objective, BFP aperture and detector fixed.

For fixed nominal incident and diffracted directions, the magnitude of the scattering vector is proportional to photon energy. Relative to a reference energy $E_0$, the nominal longitudinal scan coordinate is therefore
\[
q_\parallel=\frac{\Delta Q_\parallel}{|\mathbf Q_0|}\simeq\frac{E-E_0}{E_0}.
\]
Here $q_\parallel$ is directed along $\mathbf Q_0$ and is distinct from the imaging coordinate $q_{2\theta}$. The corresponding lattice-spacing strain, with positive values denoting an increase in spacing, is
\[
\varepsilon_{hkl}=\frac{d_{hkl}-d_{hkl,0}}{d_{hkl,0}}\simeq-q_\parallel\simeq-\frac{E-E_0}{E_0}.
\]
When scanning the energy, background subtraction and correction for variations in incident intensity are required before quantitative interpretation is possible.

Two-dimensional (or three-dimensional) scans in energy, rocking angle, (and rolling angle) provide an $q_\parallel$, $q_{\rm rock'}$, ($q_{\rm roll}$) intensity profile for each voxel. Summing over the measured rocking (and rolling) positions gives a longitudinal profile integrated over the accepted transverse reciprocal-space range. In this work, the scans in the rolling direction have been omitted. The resulting profile retains contributions from both the specimen and the instrumental response.

The centre of mass provides an estimate of the local mean axial strain relative to the chosen reference. For an adequately sampled profile in the photon-noise limit, with negligible background, its statistical uncertainty scales approximately as $\sigma_{\rm COM}\simeq s_{\rm profile}/\sqrt{N_\gamma}$, where $s_{\rm profile}$ is the r.m.s. profile width and $N_\gamma$ is the total number of detected signal photons in the profile. Narrowing the response can therefore improve the determination of its centre, while a reduction in detected intensity opposes this gain. The net effect depends on the aperture and acquisition protocol.

A more narrow axial strain profile is also relevant for DFXM data to inform on the structure and strain distribution within each voxel. A first example of this was reported by \citeasnoun{schultheiss2021}, in relation to a description of nano-twins. By inserting an aperture in the BFP, the strain resolution may mimic that of High-Resolution Lab Diffractometers, typically in the range $3\cdot10^{-4}-5\cdot10^{-4}$. This opens up for resolving asymmetric broadening and peak-tail shapes required to calculate absolute dislocation density and determining active slip systems in deformed metals and functional ceramics. It also extends the measurement limit of finite domain sizes.

\section{Experimental}\label{sec:exp}
The experimental protocol and parameters are described in this section.

\subsection{Instrument configuration}

The experiments were performed at the dedicated DFXM beamline ID03 at the European Synchrotron Radiation Facility \cite{Kutsal2019,Isern2025}. The objective comprised 87 beryllium lenslets, each with a physical aperture diameter of \SI{440}{\micro \metre}, an apex radius of curvature of $R=\SI{50}{\micro \metre}$ and a web thickness of $T = \SI{30}{\micro \metre}$. The mean centre-to-centre separation of the lenslets was \SI{1.69}{mm}. A decoherer was used to suppress speckle contrast.

An adjustable aperture with tungsten blades was positioned in the BFP of the objective. The vertical gap, $D$, was varied to restrict the reciprocal-space acceptance in the scattering plane. Images were recorded with a pco.edge 4.2 camera using a 10$\times$ optical objective.

\subsection{Specimen and DFXM data acquisition}

The specimen was an Al 1050 polycrystal with approximate dimensions of \qtyproduct{1 x 1 x 10}{mm}, prepared by electrical discharge machining and subsequently annealed to reduce residual strain. The incident beam traversed one of the 1 mm dimensions. A single grain was selected through its (111) reflection at a nominal photon energy of \SI{17}{keV}. The annealed grain served as a reference for which the mean axial strain was expected to be nearly uniform within the analysed region.

A condenser produced line illumination of the specimen with a height of \SI{820 \pm 9}{nm}. The aperture in front of the condenser was closed down to \SI{100}{\micro\metre} in the vertical direction . The sample-to-objective and sample-to-detector distances were \SI{266.5}{mm} and \SI{3.5}{m}, respectively. The total magnification was 141.3, corresponding to an effective pixel size of \SI{46.0}{nm} in the object plane perpendicular to the optical axis.

Two-dimensional scans were acquired in photon energy and rocking angle $\mu$, with the objective, BFP aperture and detector held fixed. Measurements were performed with the aperture fully open and with vertical gaps of 70, 40, 20 and \SI{10}{\micro \metre}. The scan ranges, step sizes and exposure times are listed in Table~\ref{tab:meas_parameters}.

One image was acquired at each scan point. The exposure time was \SI{0.2}{s} per image for the open, 70, 40 and \SI{20}{\micro \metre} settings, and \SI{0.4}{s} for the \SI{10}{\micro \metre} setting. The latter scan contained approximately half as many rocking-angle positions, giving approximately equal total exposure times for the complete two-dimensional scans. 

\subsection{Bright-field reference spatial calibration}

A reference spatial response was measured in bright-field geometry at \SI{19}{keV} using a JIMA resolution target (JIMA, 2025) and approximately parallel illumination over a \qtyproduct{1 x 1}{mm} area. The sample-to-objective and sample-to-detector distances were \SI{339}{mm} and \SI{5.0}{m}, respectively. The total magnification was 147.5, giving an effective pixel size of \SI{44.1}{mm}.

Sinusoidal fits to intensity profiles across the target patterns were used to determine the Michelson contrast. The normalized contrasts were fitted with the modulation transfer function of a Gaussian point-spread function. With the aperture open, this yielded a Gaussian-equivalent standard deviation of $\sigma_0=\SI{74.7}{nm}$, corresponding to \SI{176}{nm} FWHM and consistent with previous measurements on the instrument \cite{staeck2026mll}.

This value was adopted as a reference estimate for the unfiltered spatial response in the \SI{17}{keV} DFXM measurements. The additional broadening associated with reducing the aperture gap was determined from the DFXM images themselves, as described below.

\subsection{Data processing and analysis}

For each two-dimensional scan, a background image was obtained by averaging four frames at the boundaries of the energy and rocking scans, where no diffracted signal was observed. This background image was subtracted from every frame in the corresponding dataset. Incident-flux normalization was applied during the energy scans by use of a diode.

The energy coordinate was converted to axial strain as described above. Intensity-weighted first and second moments were calculated for each image pixel using DARLING \cite{Henningsson2026risoe,Shukla2026risoe}. The first moment gives the local centre of mass (COM), while the second moment describes the width of the local diffraction profile in the longitudinal direction. The local widths were summarized by their median within a selected region of interest (ROI).

Profiles integrated over the ROI were obtained by summing the intensity over the accepted pixels and the rocking-angle positions. These profiles were fitted with a super-Gaussian; the function and its FWHM conversion are given in Eqs.~\ref{eq:super_gaussian} and \ref{eq:fwhm_super_gaussian} of the Supplementary Information.
The same functional form was used to fit histograms of the local COM values within the ROI. The widths of these histograms characterize the spatial distribution of the estimated mean strain.

The additional spatial broadening at each aperture setting was estimated using a Gaussian convolution model. The open-aperture image served as the reference. For each reduced gap, the width of the additional Gaussian kernel was varied to maximize the Pearson correlation between the convolved reference image and the corresponding measured image. Denoting the fitted standard deviation of this kernel by $s_D$, the effective spatial response was estimated as
\begin{equation}
\sigma_{\rm sp}(D)=\sqrt{\sigma_0^2+s_D^2}.
\label{eq:spatial_width}
\end{equation}
Uncertainties in the fitted additional blur were estimated from the standard deviation of the bootstrap distribution of $s_D$.

To compare the COM distributions at a common estimated spatial resolution, all datasets were matched to the \SI{10}{\micro\metre} aperture setting. Within the Gaussian approximation, the required additional kernel has standard deviation
\begin{equation}
s_{\rm add}(D)=\sqrt{s_{10}^2-s_D^2},
\label{eq:matching_kernel}
\end{equation}
where $s_{10}$ is the fitted additional blur for the \SI{10}{\micro\metre} setting relative to the open reference. Each image in the complete energy--rocking stack was convolved spatially with this kernel before the COM maps were recalculated. The same ROI and grain mask were used throughout the analysis, including the comparisons before and after spatial-resolution matching.

\begin{table}
\caption{Measurement parameters for the dark-field measurements.}
\label{tab:meas_parameters}
\begin{tabular}{lccccc}
\hline
\shortstack{aperture\\/ $\mu$m} & \shortstack{exp. time\\/ s} & \shortstack{mono. angle\\range / $^\circ$} & \shortstack{mono. angle\\step / \SI{}{\milli \degree}}  & \shortstack{$\mu$ range\\/ $^\circ$} & \shortstack{$\mu$ step\\/ $^\circ$}\\
\hline
open & 0.2 & 0.04 & 0.666 & 0.2 & 0.01\\
70 & 0.2 & 0.02 & 0.333 & 0.12 & 0.006\\
40 & 0.2 & 0.04 & 0.666 & 0.1 & 0.005\\
20 & 0.2 & 0.04 & 0.666 & 0.1 & 0.005\\
10 & 0.4 & 0.01 & 0.166 & 0.1 & 0.01\\
\hline
\end{tabular}
\end{table}

\section{Results}\label{sec_results}

\begin{figure}
\begin{center}
\includegraphics[width=1\linewidth]{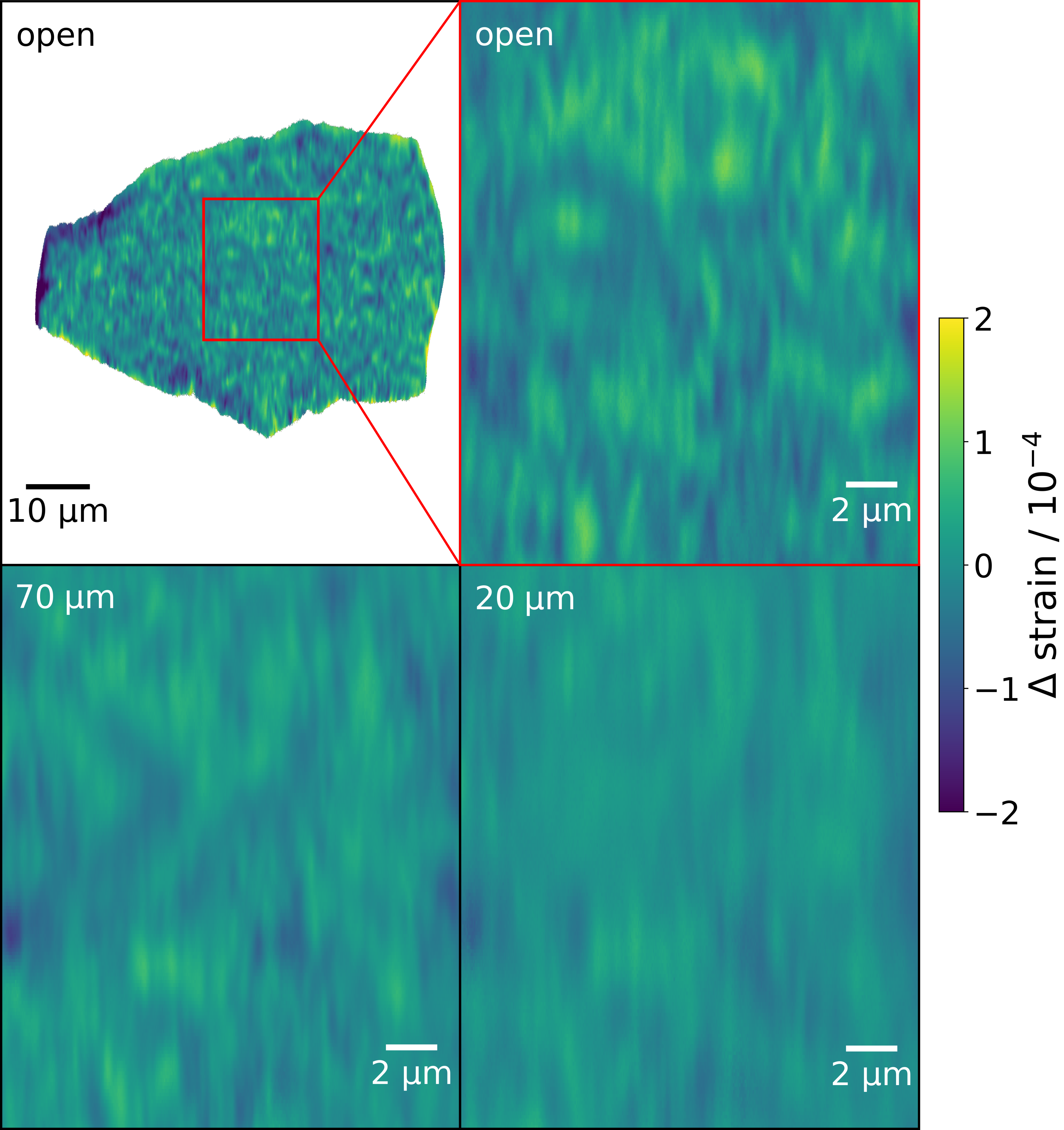}
\caption{Strain maps of the grain of the unstrained Al 1050 sample imaged with different aperture sizes in the BFP. The top left shows the whole grain with the open aperture. The ROI that is used for analysis in subsequent figures is shown in red. The other panels show DFXM images for the ROI for different aperture sizes from the open position over \SI{70}{\micro\metre} down to \SI{20}{\micro\metre}. The loss in spatial resolution in the vertical direction is clearly visible.}
\label{fig:image_evolution}
\end{center}
\end{figure}

The effect of the vertical BFP aperture gap was characterized using diffraction profiles and strain maps from the same annealed aluminium grain. The grain and the selected region of interest (ROI) are shown in Fig.~\ref{fig:image_evolution}. The quantitative comparisons below use the same ROI and grain mask throughout.

\subsection{Narrowing of the axial diffraction profiles}

\begin{figure}
\begin{center}
\includegraphics[width=1\linewidth]{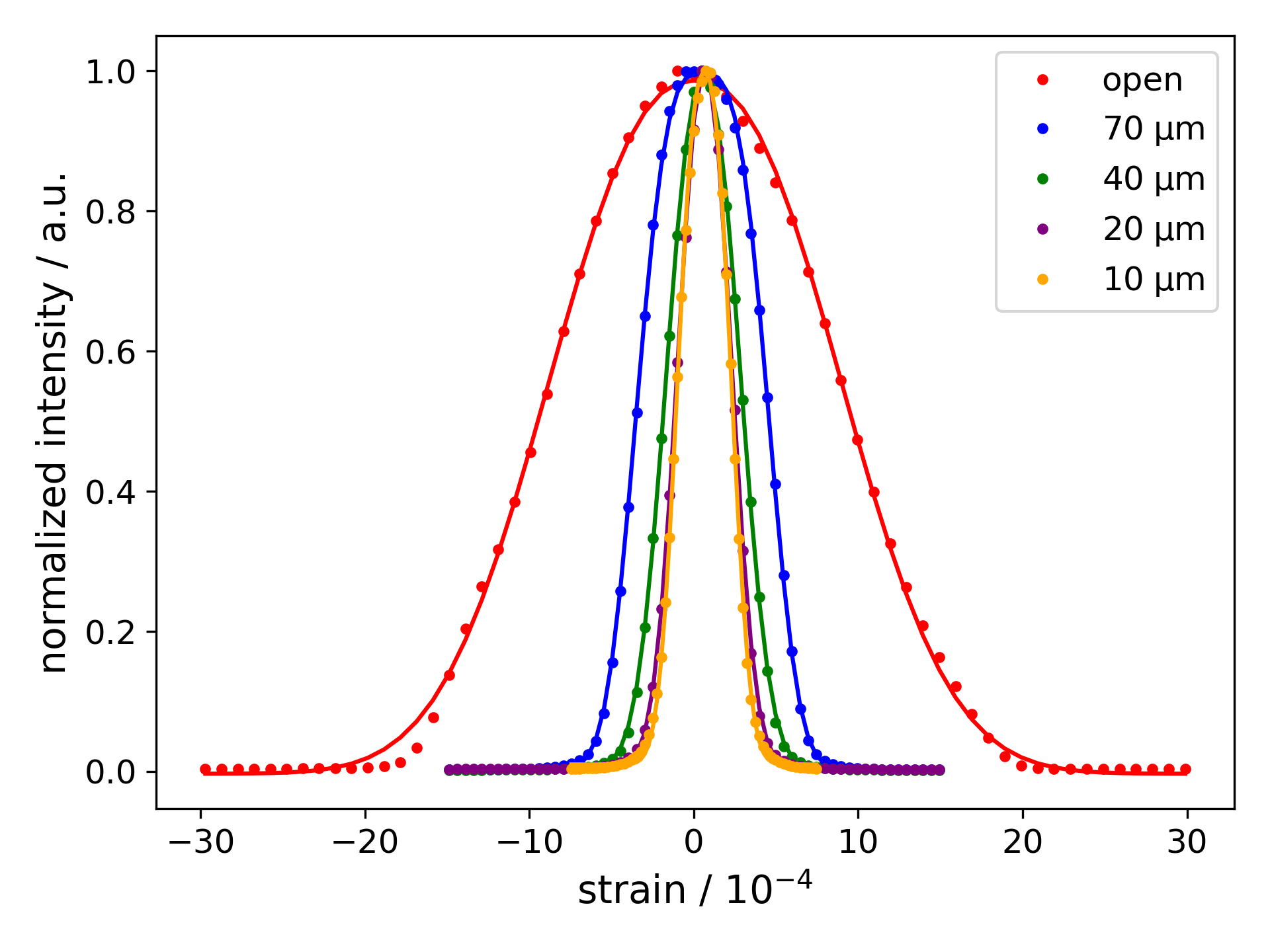}
\caption{Results for the axial strain scans for different aperture sizes (dots). The normalized longitudinal strain response is integrated over the ROI visible in Fig.~\ref{fig:image_evolution} and over the $\mu$ rocking steps. The curves are the results of fitting with super-Gaussians; results are listed in Tab. S1.}
\label{fig:strain_curves}
\end{center}
\end{figure}

Fig.~\ref{fig:strain_curves} shows the axial diffraction profiles obtained by integrating over the ROI and the rocking-angle scan. Restricting the BFP aperture produces a substantial narrowing of these profiles. The FWHM obtained from the super-Gaussian fits decreases from \num{1.933e-3} with the aperture open to \num{8.127e-4} at $D=\SI{70}{\micro\metre}$, \num{4.970e-4} at \SI{40}{\micro\metre} and \num{3.677e-4} at \SI{20}{\micro\metre}. Relative to the open configuration, the reductions at 70 and \SI{20}{\micro\metre} correspond to factors of approximately 2.4 and 5.2, respectively. The complete fit parameters are given in Table S1.

Reducing the gap further, from \SI{20}{\micro\metre} to \SI{10}{\micro\metre}, changes the fitted FWHM to \num{3.500e-4}, a further reduction of approximately 5\%. Thus, the FWHM of the ROI-integrated profile approaches a limiting value over the range of gaps investigated. The remaining width can contain both instrumental and specimen contributions; their relative importance is not determined by this figure.

\begin{figure}
\begin{center}
\includegraphics[width=1\linewidth]{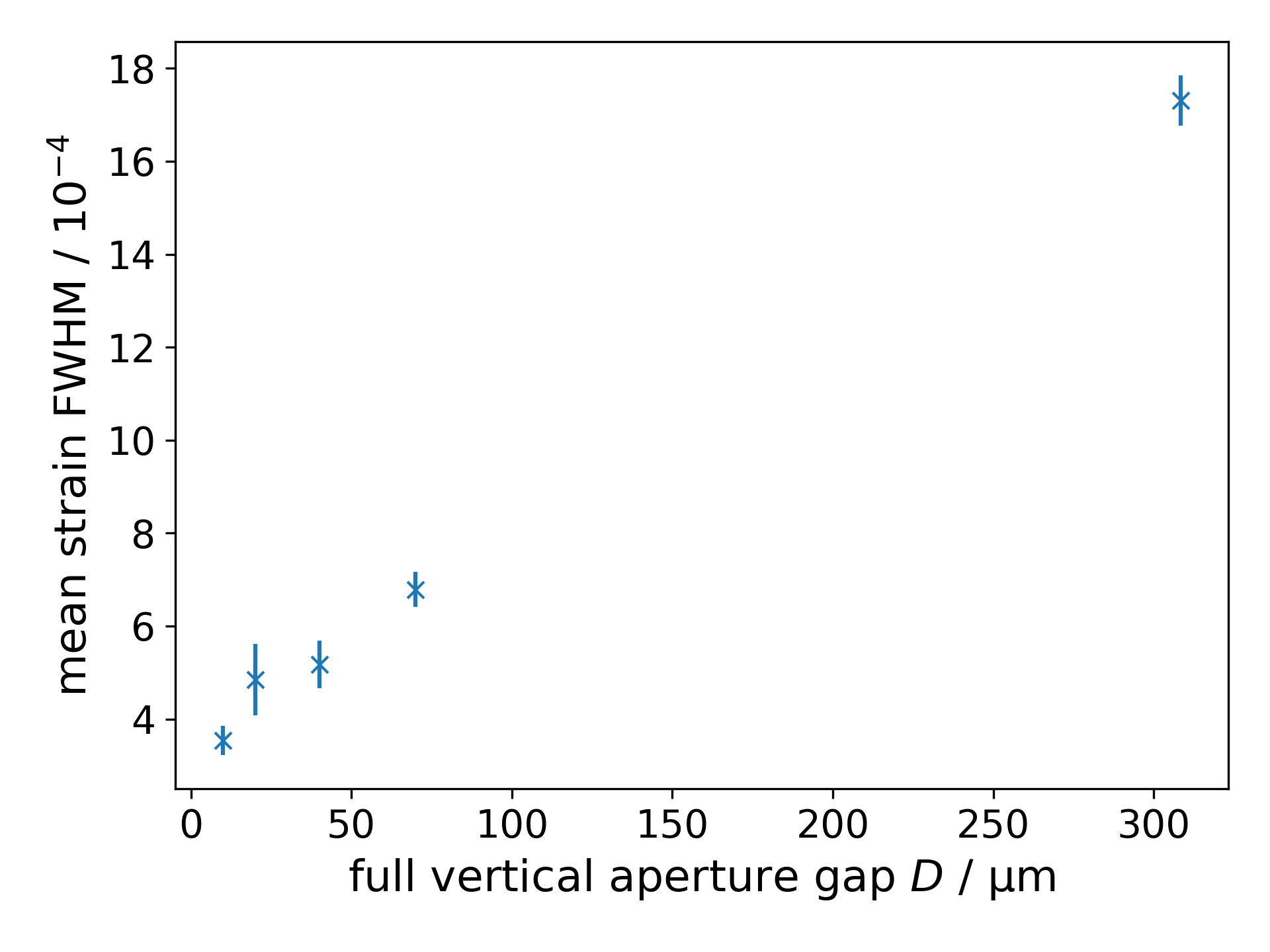}
\caption{The mean of the distributions of the FWHM of the voxel strain profiles as function of aperture gap. The statistics relates to the ROI of the grain, shown in Fig.~\ref{fig:image_evolution}. The error bars indicate the standard deviation of the FWHM. The statistical uncertainties are negligible.}
\label{fig:strain_FWHM}
\end{center}
\end{figure}

Fig.~\ref{fig:strain_FWHM} provides a complementary characterization based on the individual local diffraction profiles. Their mean Gaussian-equivalent width, obtained from the intensity-weighted second moments, also decreases as the aperture gap is reduced. The aperture therefore narrows the measured response at the level of individual image pixels as well as in the ROI-integrated profiles. The mean local width continues to decrease between \qty{20}{\micro\meter} and \qty{10}{\micro\meter}. (These local moment-based widths and the fitted FWHMs in Fig.~\ref{fig:strain_curves} use different width definitions and spatial weightings, as discussed in the Supplementary Information.) Notably the limiting width for small gaps are nearly identical in Figs.~\ref{fig:strain_curves} and Fig.~\ref{fig:strain_FWHM}, suggesting that the limitation is lens aberration.

\subsection{Spatial broadening}

For a sufficiently small aperture gap the data will be subject to spatial smearing due to diffraction, cf.~Eq.~\ref{eg-sigma_slit}. The COM strain maps in Fig.~\ref{fig:image_evolution} show this change in spatial detail. The open-aperture image contains fine contrast variations within the ROI. These variations become less distinct as the gap is reduced, with pronounced smoothing at \qty{20}{\micro\meter}. The broadening occurs predominantly in the vertical direction, corresponding to the direction in which the aperture restricts the angular acceptance.

\begin{figure}
\begin{center}
\includegraphics[width=1\linewidth]{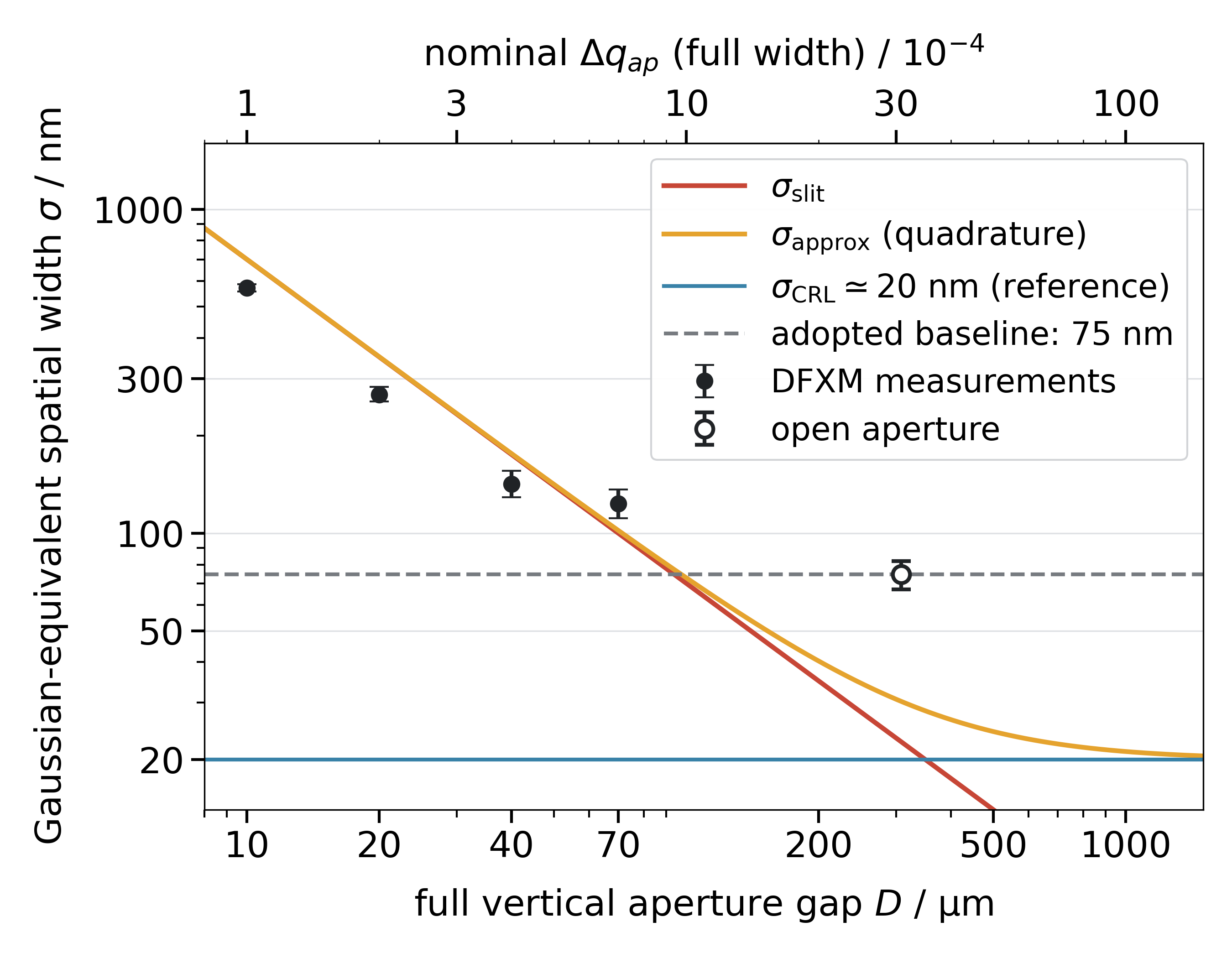}
\caption{Spatial response as a function of full vertical BFP aperture gap for the \qty{17}{keV} Al(111) configuration. The analytical slit contribution $\sigma_{\rm slit}$ is calculated from Eq.~\ref{eg-sigma_slit}. An approximate ideal Gaussian objective width of \qty{20}{nm} and the quadrature combination are shown as references. The dashed line is the adopted \qty{75}{nm} Gaussian-width baseline from bright-field characterization. DFXM points are shown as filled circles, while the open circle marks the bright field measurement for the setting with a \qty{308}{\micro\meter} effective aperture gap defined by the CRL. The upper axis gives the nominal full aperture acceptance $\Delta q_{\rm ap}=D/[2\sin (\theta) \,F]$.}
\label{fig:BFP_res}
\end{center}
\end{figure}

The Gaussian image-matching analysis described in the Experimental section quantifies this additional spatial broadening. The estimated spatial response remains close to that of the open configuration at \qty{70}{\micro\meter}, but deteriorates substantially at smaller gaps. The estimated spatial FWHM is approximately \qty{0.6}{\micro\meter} at \qty{20}{\micro\meter} and \qty{1.3}{\micro\meter} at \qty{10}{\micro\meter}, as shown in Fig.~\ref{fig:BFP_res}. The spatial resolution between the open case and the \qty{70}{\micro\meter} aperture is similar, but the \qty{70}{\micro\meter} image is lacking contrast due to the narrower strain distribution (see Fig.~\ref{fig:strain_FWHM}).

The experimental data are seen to follow theory  in Fig.~\ref{fig:BFP_res}.

\subsection{Distribution of local COM values}

\begin{figure}
\begin{center}
\includegraphics[width=1\linewidth]{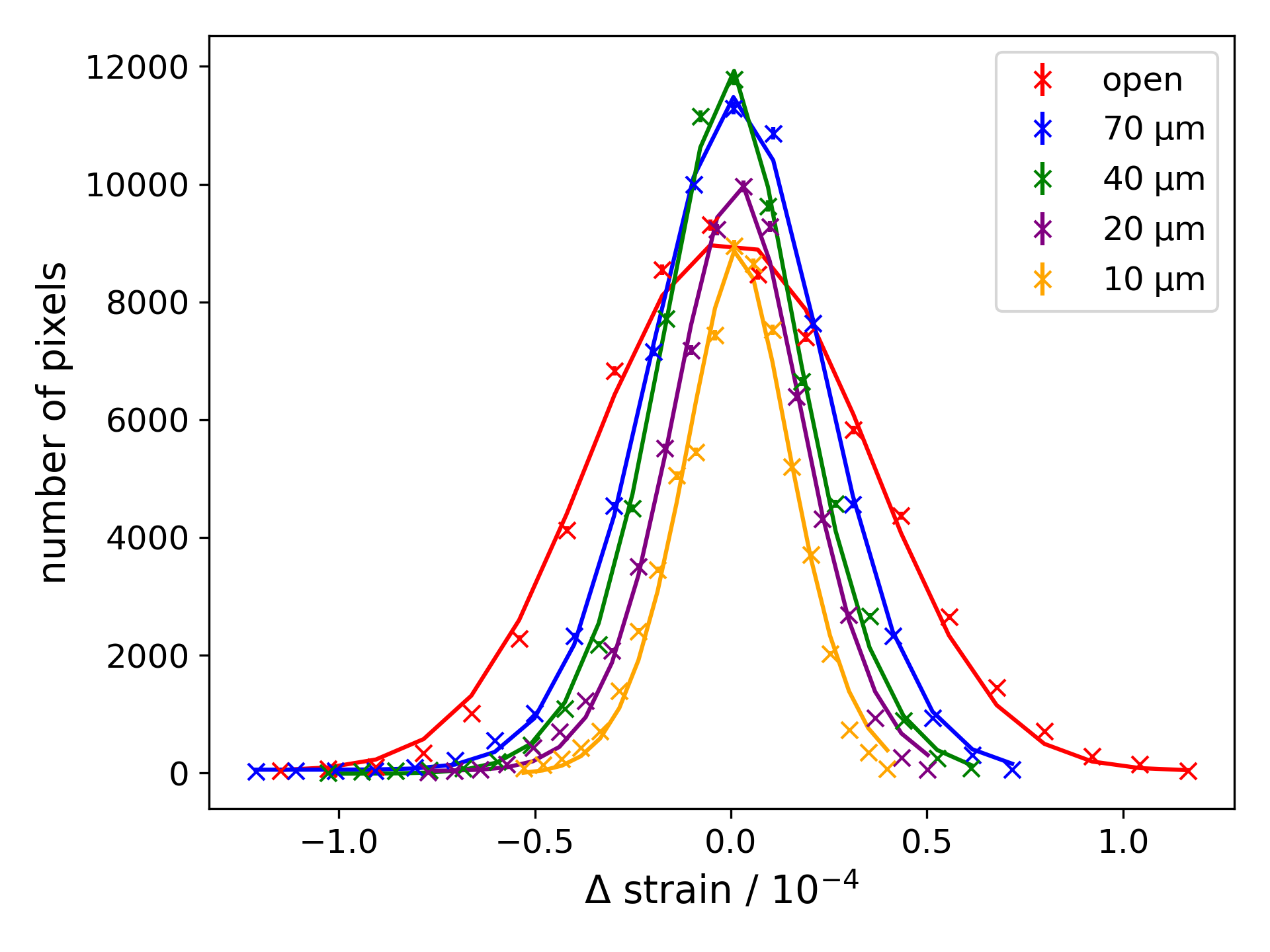}
\caption{Histograms of the axial strain in each voxel within the ROI, determined as the centre of mass of the strain scan for different aperture sizes. Also shown are the fits with a super-Gaussian with a resulting FWHM of $(0.82\pm0.03)\cdot10^{-4}$ for the open case. All resulting FWHMs are shown in Tab.~\ref{tab:strain_fwhm_blurred}.}
\label{fig:intragrain_strain}
\end{center}
\end{figure}

Fig.~\ref{fig:intragrain_strain} shows the distributions of local COM strain values within the ROI for the original datasets. The distributions become narrower as the aperture gap decreases. Their fitted FWHMs are listed in Table~\ref{tab:strain_fwhm_blurred}, decreasing from \num{8.2e-5} for the open configuration to \num{3.22e-5} at \qty{10}{\micro\meter}, corresponding to a reduction by a factor of approximately 2.5. With the acquisition parameters in Table~\ref{tab:meas_parameters}, the total exposure times for the complete energy--rocking scans were approximately equal across the aperture settings.

These numbers constitute an upper limit to the strain accuracy, as the sample is not a perfect crystal. Hence, they  indicate that DFXM axial strain studies with a relative axial strain precision on the \num{e-5} scale is feasible under the present measurement conditions. Notably, this approximately matches the measured strain accuracy in the rocking direction.

\begin{figure}
\begin{center}
\includegraphics[width=1\linewidth]{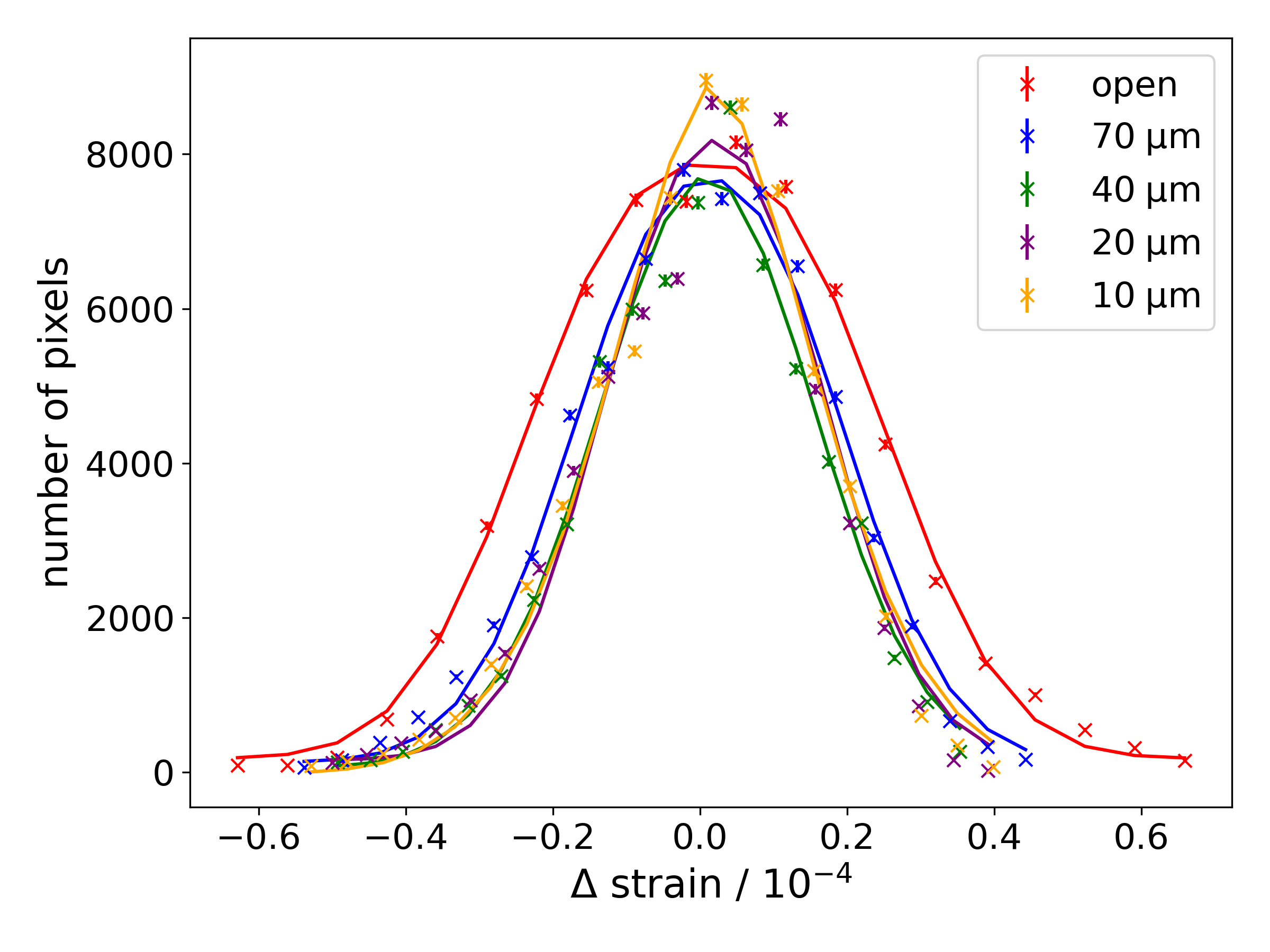}
\caption{Histograms of the local axial-strain COM within the ROI after matching all aperture datasets to the estimated spatial response of the \qty{10}{\um} case. Gaussian blurring was applied to each intensity image in the complete energy--rocking stack before recalculating the COM maps. The same ROI and grain mask were used throughout. The FWHMs determined by super-Gaussian fits are shown in Table~\ref{tab:strain_fwhm_blurred}.}
\label{fig:intragrain_strain_blurred}
\end{center}
\end{figure}

Spatial averaging can also reduce the variation of COM values within an image. To account for the different spatial responses, the complete intensity stacks were therefore matched to the estimated spatial resolution of the \qty{10}{\micro\meter} dataset before recalculating the COM maps. The resulting distributions are shown separately in Fig.~\ref{fig:intragrain_strain_blurred}. FWHMs obtained by fitting to a super-Gaussian are listed in Table~\ref{tab:strain_fwhm_blurred}. After matching, their FWHMs decrease from \num{5.18e-5} for the open configuration to \num{3.22e-5} for the \qty{10}{\micro\meter} setting. A reduction by a factor of approximately 1.6 therefore remains at a common estimated spatial resolution.

\begin{table}
\caption{FWHM of the strain distributions for the original and blurred datasets at different aperture sizes.}
\label{tab:strain_fwhm_blurred}
\begin{tabular}{lcc}
\hline
aperture / \SI{}{\micro\metre} & original FWHM / $10^{-4}$ & blurred FWHM / $10^{-4}$\\
\hline
open & $0.82 \pm 0.03$ & $0.518 \pm 0.013$\\
70 & $0.521 \pm 0.009$ & $0.404 \pm 0.015$\\
40 & $0.420 \pm 0.012$ & $0.35 \pm 0.03$\\
20 & $0.392 \pm 0.013$ & $0.34 \pm 0.03$\\
10 & $0.322 \pm 0.019$ & $0.322 \pm 0.019$\\
\hline
\end{tabular}
\end{table}


\subsection{Choice of aperture gap}

\begin{figure}
\begin{center}
\includegraphics[width=1\linewidth]{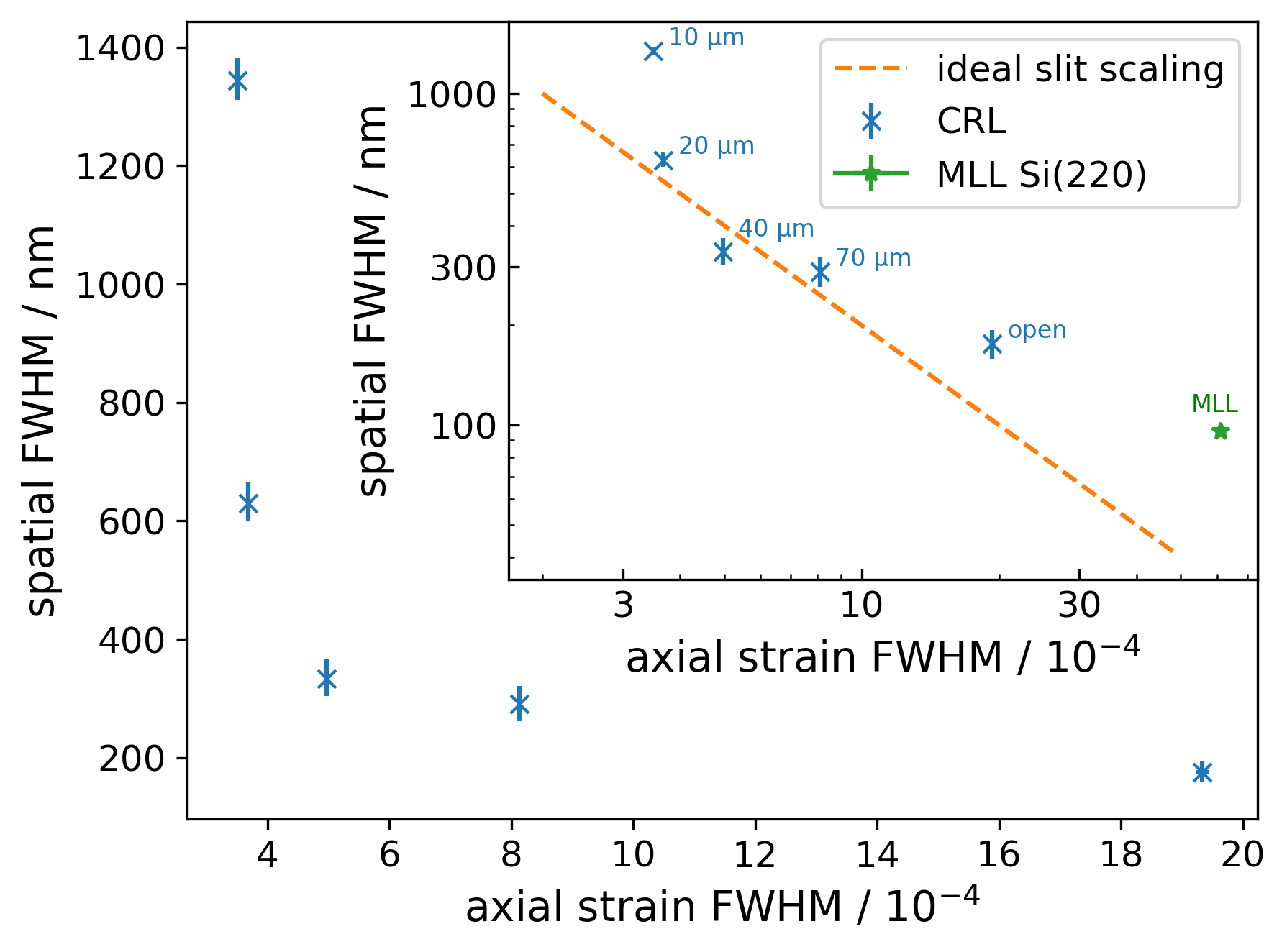}
\caption{The correlation between the in plane spatial resolution and the axial strain resolution for a \qty{17}{\keV} study of Al (111). For the case with no aperture, a spatial resolution (FWHM) of \qty{176}{\nm} is assumed from the bright-field measurements, with a 10\% uncertainty budget. The other data points are inferred from DFXM measurements, see text. Both spatial and strain resolutions are defined by the FWHM.
The inset replots the same data on logarithmic axes and includes an open-MLL benchmark from \citeasnoun{staeck2026mll}.  The dashed orange line shows the ideal slit-scaling reference for
Al(111), $W_xW_\varepsilon\simeq\qty{0.20}{\nm}$, assuming that the spatial
broadening and measured axial width are dominated by the BFP aperture.
}
\end{center}
\label{fig:strain_spatial}
\end{figure}

Fig.~\ref{fig:strain_spatial} summarizes the relation between the
estimated spatial FWHM, $W_x$, and the FWHM of the ROI-integrated
axial diffraction profile, $W_\varepsilon$. The aperture dependence
of these quantities can be understood by combining the
reciprocal-space selection in Eq.~\ref{eq-BFP_2theta} with the
aperture-diffraction contribution in Eq.~\ref{eg-sigma_slit}
\cite{Pedersen2018c}. For a full aperture gap $D$, the accepted
interval in the $q_{2\theta}$ direction is
$\Delta q_{\rm ap}=D/[2\sin (\theta) \,F]$, where
$F=f_N/\cos(N\varphi)$. Hence,
\begin{equation}
\sigma_{\rm slit} \, \Delta q_{\rm ap}
\simeq\frac{0.365\lambda}{2\sin(\theta)}
=0.365 \, d_{hkl}.
\label{eq:spatial_reciprocal_tradeoff}
\end{equation}
The product is independent of aperture gap and focal length.
It expresses the Fourier trade-off between transverse spatial
resolution and angular selection. The coefficient 0.365 reflects
the Gaussian-fit spatial width and the full slit acceptance used
here. For true r.m.s. widths of Fourier-conjugate intensity
distributions with finite second moments, the corresponding
uncertainty relation is
$\sigma_x\sigma_q\geq d_{hkl}/(4\pi)$.
The derivation and the distinction between these width conventions
are given in the Supplementary Information.

To compare Eq.~\ref{eq:spatial_reciprocal_tradeoff} with the
quantities plotted in Fig.~\ref{fig:strain_spatial}, consider the
limit in which both responses are dominated by the aperture.
The Gaussian-equivalent spatial FWHM is then
$W_x\simeq2\sqrt{2\ln2}\,\sigma_{\rm slit}$.
With a negligible contribution from the remaining rocking
response, projection onto the axial coordinate gives
$W_\varepsilon\simeq\cos (\theta)\,\Delta q_{\rm ap}$.
For Al(111) at \qty{17}{keV}, this yields

\[
W_xW_\varepsilon
\simeq0.860 \, d_{111}\cos(\theta)
\simeq \SI{0.2}{nm}.\]
This is the fixed normalization of the dashed orange line in the
inset of Fig.~\ref{fig:strain_spatial}. It represents ideal slit
scaling under the stated assumptions; its coefficient has not
been fitted to the measurements.

The measured response exhibits three operating regimes.
Restricting the aperture from the open configuration to
\qty{70}{\um} substantially narrows the axial profile while
retaining approximately the same spatial resolution.
Between \qty{70}{\um} and \qty{40}{\um}, the measured widths follow an
approximately inverse relation. Their products
$W_xW_\varepsilon$ are approximately 0.15--\qty{0.16}{\nm},
about 20--25\% below the ideal reference.
The model therefore captures the scale and intermediate trend,
although it does not reproduce the absolute normalization exactly.

At smaller gaps, the spatial width continues to increase
approximately as $1/D$, as shown in Fig.~\ref{fig:BFP_res},
whereas the measured axial profile no longer narrows in proportion
to $D$. Reducing the gap from 20 to \qty{10}{\um} approximately
doubles the spatial FWHM, while reducing the ROI-integrated axial
FWHM by only about 5\%. This explains the departure from the
inverse relation in Fig.~\ref{fig:strain_spatial}: the nominal
aperture acceptance remains proportional to the gap, but the
measured profile retains additional instrumental and/or specimen
contributions. The limiting ROI-integrated width alone does not
establish their relative importance.

For the present configuration, the \qty{70}{\um} setting is therefore
a useful choice when retaining spatial detail is a priority.
Smaller gaps provide narrower local diffraction profiles at the
cost of increased spatial averaging. Although the ROI-integrated
width changes little below \qty{20}{\um}, the median local profile
width and the COM-distribution width continue to decrease.
The preferred gap consequently depends on whether the measurement
prioritizes spatial detail, discrimination of local diffraction
profiles or precision of the estimated mean strain. The Fourier
relation constrains optical response widths, whereas the precision
of a profile-centre estimate also depends on photon statistics
and the acquisition protocol.

\section{Discussion}\label{sec_discussion}

\subsection{Interpretation and practical performance}

The BFP aperture provides a practical means of adjusting the balance between spatial resolution, diffraction-profile width and precision of the estimated mean strain. Moderate restriction of the aperture improves axial discrimination while preserving most of the spatial detail. Stronger restriction narrows the local diffraction profiles further, with an accompanying increase in spatial averaging. The reduction in COM scatter that remains after matching the estimated spatial response shows that the benefit extends beyond the smoothing of the images. 

The deviation of the \qty{10}{\um} data from the predicted Fourier relationship (the orange line in Fig.~\ref{fig:strain_spatial}) requires attention. It may in part be caused by CRL aberrations: Earlier BFP measurements identified diffuse intensity attributed to aberrations of the objective \cite{Poulsen2018}. 

However, a key limitation comes from the effect on the strain resolution by the incoming beam divergence - caused by the use of a condenser. This divergence can be adjusted by inserting an aperture (a slit) just upstream of the condenser. In this work, this aperture was set to a vertical gap of \SI{100}{\micro\metre}, implying a loss in flux. In the Supplementary Information we derive equations for the dependence of the width of the reciprocal space resolution function in the  three directions for typical DFXM settings. Inserting values, a limiting axial strain resolution of is found, corresponding to the results in Fig.~\ref{fig:strain_spatial}). This clearly illustrates the relevance of optimizing the effective aperture of the condenser. 

For completeness, the Supplementary Information comprises a comprehensive treatment of the reciprocal space resolution function as function of energy bandwidth and incident divergence and for a series of typical DFXM modalities: combinations of box or line beam, CRL or MLL objective and monochromatic or pink beam configurations. 

The established control of angular acceptance by insertion of apertures in the BFP and in front of the condenser 
is relevant to established DFXM studies of domains and defects in general \cite{Simons2019,Yildirim2023ExtensiveAluminum}, as well as to approaches using structured apertures \cite{Gursoy2025}. It also provides an additional operating parameter for accelerated and volumetric acquisition methods \cite{pelaez2026benchmarking,yildirim2026pink,Shukla2026}, pink-beam implementations \cite{yildirim2025,LaBella2026}, and stroboscopic measurements \cite{Zhou2025}. In each case, the accepted reciprocal-space range should be chosen together with the spatial resolution, transmitted intensity and temporal sampling required by the scientific question.

\subsection{Improved objectives}

Objectives with a larger usable numerical aperture can improve the spatial-resolution baseline while transmitting a broader range of reciprocal space. The open-MLL benchmark in the inset of Fig.~\ref{fig:strain_spatial} illustrates this alternative operating regime \cite{staeck2026mll}. It combines a longitudinal response FWHM of \num{6.13e-3}, measured for Si(220) at \qty{19}{\keV}, with a Gaussian-equivalent vertical spatial FWHM of approximately \qty{96}{\nm}. The latter is derived from the bright-field
10\% MTF half-period of \qty{59.8}{\nm}, assuming a Gaussian point-spread function. The MLL objective therefore extends the comparison towards finer spatial resolution and broader longitudinal acceptance.

Equation~\ref{eq:spatial_reciprocal_tradeoff} provides a common basis for interpreting this trade-off. For the ideal slit model, the spatial--reciprocal-space product is independent of focal length. A shorter focal length therefore requires a proportionally smaller physical gap to retain the same reciprocal-space acceptance. Improved objectives can reduce the spatial baseline and additional broadening caused by optical imperfections, while a sufficiently restrictive BFP aperture retains a diffraction contribution. The measured CRL and MLL responses do not establish a single numerical FWHM-product relation: the pupil shapes, width definitions, selected reflections and other contributions to the measured response differ. The general result is the Fourier scaling underlying the trade-off.

In the CRL case, for Al(111), selecting a full reciprocal-space interval $\Delta q_{\rm ap}=\num{5e-4}$ gives an aperture-diffraction contribution of approximately \qty{400}{\nm} spatial FWHM, cf.~Fig.\ref{fig:strain_spatial}. At \qty{19}{\keV}, this acceptance would require a gap of approximately \qty{2}{\um} for an MLL objective with a mean focal length of \qty{14.25}{\mm}
\cite{staeck2026mll}, compared with approximately \qty{35}{\um} for a CRL with $F=\qty{0.25}{\meter}$. These are first-order estimates for the aperture contribution. The smaller gaps, field-dependent pupil and short working distance of MLLs must be considered when implementing BFP selection. Fresnel zone plates offer another possible implementation, supported by full-field hard X-ray imaging at comparable photon energies \cite{Takeuchi2021}. Objective selection should therefore consider optical quality and usable numerical aperture together with transmission, working distance and the aperture dimensions required for the intended reciprocal-space acceptance.

The Fourier scaling has a useful implication for dislocation imaging. Outside the core of an isolated straight dislocation, the elastic distortion varies as $b/r$, where $b$ is the Burgers-vector magnitude and $r$ is the distance from the core
\cite{Poulsen2021}. For a fixed diffraction geometry, the selected normalized reciprocal-space displacement can be written as $q_{\rm disl}(r,\psi)=C(\psi)b/r$, with $C$
incorporating elasticity and the projection of strain and lattice rotation. $\psi$ is the polar angle around the dislocation line. For a diffraction-limited response with a fixed pupil shape, write $w\Delta q=c_p d_{hkl}$, where $w$ is a characteristic spatial-response width, $\Delta q$ is the selected reciprocal-space width and $c_p$ depends on the pupil and width conventions. At a distance $r=uw$ from the core,
\[
\frac{q_{\rm disl}(uw,\psi)}{\Delta q}
=\frac{C(\psi)}{u c_p}\frac{b}{d_{hkl}}.
\]
The aperture scale and focal length cancel. Broader reciprocal-space acceptance can therefore be accompanied by finer spatial resolution, giving access to larger distortions
closer to the core. Conversely, narrower acceptance increases both the characteristic extent of the selected dislocation field and the spatial-response width.

This scaling has complementary implications for dislocation imaging. It supports the use of CRLs, MLLs and FZPs to probe dislocation fields at different physical scales, provided that the selected reflection and diffraction geometry are sensitive to the dislocation. At the same time, changing the objective alone cannot eliminate the Fourier coupling between spatial resolution and reciprocal-space acceptance in conventional
aperture-selected DFXM. In the ideal scaling regime considered above, and for a fixed pupil shape, the ratio $q_{\rm disl}/\Delta q$ at fixed $r/w$ is unchanged. Finer
spatial resolution therefore does not, by itself, imply a stronger dislocation signal relative to the selected reciprocal-space width. Improved objectives remain valuable
because they can reduce aberrations and bring the instrument closer to its ideal performance; differences in pupil shape, diffraction geometry and photon statistics also affect the attainable contrast. Nevertheless, objective optimization alone does not remove the underlying trade-off. A central implication of the present analysis is therefore the motivation to develop DFXM modalities that obtain complementary information and combine it through suitable reconstruction methods. Such approaches should seek to improve the joint recovery of spatial structure and local lattice distortion beyond the practical limitations of conventional aperture-selected imaging, while respecting the Fourier uncertainty relation governing each optical response.

\subsection{Practical operation}

The axial positioning tolerance of an aperture used for intensity selection can be estimated geometrically. In a first-order paraxial description at high magnification, a displacement of the slit by $\Delta\ell$ along the optical axis  introduces a coupling between specimen position and the selected angular window. Across an object-plane field of width $W$, the edge-to-edge displacement of this window corresponds to approximately $|\Delta\ell|W/F$ in the aperture plane. Requiring this displacement to remain small compared with the gap gives
\begin{equation}
\frac{|\Delta\ell|W}{FD}\ll1.
\label{eq:axial_aperture_tolerance}
\end{equation}
For example, with $F=\qty{0.25}{\meter}$, $W=\qty{100}{\um}$ and $D=\qty{20}{\um}$, an axial displacement of \qty{1}{\mm} produces a window shift of \qty{0.4}{\um} across the field, or 2\% of the gap. This indicates relatively relaxed axial positioning requirements for intensity selection in the CRL configuration. (Transverse positioning has a different role: it directly sets the centre of the accepted reciprocal-space interval and should be controlled to a suitable fraction of the gap.)

The tolerances are different for short-focal-length objectives such as MLLs. At fixed reciprocal-space acceptance and field width, $D$ scales with $F$, so the axial tolerance implied by the above criterion scales with $F^2$. Phase-sensitive BFP operations require an additional assessment of propagation and coherence beyond this geometrical intensity-selection criterion.

\subsection{Alternative sampling and further applications}

Alternative sampling strategies may provide additional control of the relation between angular sampling and spatial response. Overlapping-aperture measurements have already been used for local reciprocal-space mapping \cite{Jakobsen2019}. A related approach would scan a knife edge through the BFP: in a geometrical description with a common spatial response, differences between neighbouring positions select the intervening angular interval. Reconstruction from complementary Fourier-space measurements has precedents in optical ptychography \cite{Ou2014} and in phase and objective-aberration recovery for thin-film DFXM \cite{Carlsen2022}. Application to bulk DFXM would require a model accounting for the changing spatial response, position--angle coupling, partial coherence and noise in the differential signals.

BFP apertures also offer opportunities for spatially resolved small-angle scattering. An annular aperture could select a radial band of scattering vectors, while a slit or sector could additionally select scattering direction. For approximately parallel illumination, radial position $\rho$ in the BFP corresponds to a scattering-vector magnitude $Q\simeq2\pi\rho/(\lambda F)$. Scanning the selected band could therefore generate images sensitive to different structural length scales or orientations, including periodicities smaller than the spatial resolution of the microscope. Related combinations of real- and reciprocal-space information have been demonstrated for colloidal structures \cite{Byelov2013}, and small-angle dark-field and directional contrast have been demonstrated in transmission X-ray microscopy \cite{Wirtensohn2024,Wirtensohn2026}. The accessible range of $Q$ would depend on the illumination, objective acceptance, suppression of the direct beam and spatial broadening introduced by the aperture.

At XFELs, adjustable BFP acceptance could be combined with single-pulse DFXM imaging \cite{Holstad2023,Dresselhaus2023} to select diffraction contributions without repositioning the objective or detector. Where changes in the incident spectrum produce angularly separated diffracted contributions, an aperture could reject signals outside a chosen angular interval. The interpretation requires the coupling between photon energy, lattice spacing and diffraction angle to be considered. A BFP aperture therefore provides angular selection rather than an independent photon-energy bandpass, and spectral characterization remains necessary when interpreting pulse-to-pulse contrast changes. The opportunity is to tailor the accepted diffraction signal to the structural dynamics of interest while retaining single-pulse temporal resolution.

Finally, analogous control can be applied in the rolling reciprocal-space direction by restricting the orthogonal BFP gap, with a corresponding spatial-resolution cost in the conjugate image direction. Two independently adjustable gaps define a two-dimensional reciprocal-space region of interest; translating the aperture changes its centre, while changing the gaps adjusts its extent. Combined with rocking scans, these operations provide a flexible basis for local reciprocal-space mapping \cite{Jakobsen2019}. The selected reciprocal-space variations can contain contributions from both lattice orientation and strain.

\section{Conclusion}

In this work, we have shown that a back focal plane aperture turns the angular acceptance of a DFXM objective into an experimental parameter rather than a fixed property of the instrument. Our experimental results quantify, over a range of aperture gaps, what this choice gains in reciprocal space and what it costs in real space. The balance between real- and reciprocal-space resolution can therefore be tuned to the scientific question rather than accepted as given. A moderate aperture improves strain resolution substantially at little cost and is a sensible default for strain mapping. Narrower apertures are justified when precise mean strain or the shape of local diffraction profiles matters more than spatial detail, although their benefit diminishes beyond a certain point.


These results provide a practical guideline for aperture selection. When spatial detail matters, a moderate gap should be the default, as it improves strain resolution at little cost. For an annealed aluminium grain at \qty{17}{\keV}, a \qty{70}{\um} gap narrows the axial strain response by a factor of 2.4 with almost no loss in spatial resolution. When the aim is precise mean strain or the shape of local diffraction profiles, narrower gaps are worthwhile, provided the loss in spatial resolution is acceptable. A \qty{20}{\um} gap improves the strain resolution by a factor of about 5 , while the spatial resolution degrades to approximately \qty{0.6}{\um}. Below about \qty{20}{\um} aperture size, the returns diminish, as the axial width approaches a limit set by the remaining instrumental and specimen contributions. Since the trade-off follows a Fourier relation that is independent of focal length, the same guideline applies to CRLs, MLLs and zone plates, and Eq.~\ref{eq:spatial_reciprocal_tradeoff} gives a first estimate of the gap required for a given objective and strain resolution. Better optics with correction plates can reduce aberrations, but not the trade-off itself. Going beyond it will require DFXM modalities that combine complementary measurements, such as scanned or overlapping apertures, through suitable reconstruction. The experimental basis we established here provides a starting point for developing them.



\section{Acknowledgment}

We thank ESRF for providing the beamtime at ID03. We acknowledge financial support from the ERC Advanced Grant nr. 885022, from the Danish ESS lighthouse on hard materials in 3D, SOLID and from the Villum Investigator grant nr. 73771. CY acknowledges support from the ERC Starting Grant nr. 10116911.

ChatGPT (OpenAI) and Claude (Anthropic) were used to assist with manuscript drafting and revision, numerical
estimates and preparation of selected plots. The authors take responsibility for the verification of all AI-assisted material and for the accuracy and integrity of the final
manuscript.

\section{Supplementary Information}
\label{sec:supplementary}
\setcounter{equation}{0}
\renewcommand{\theequation}{S\arabic{equation}}
\renewcommand{\theHequation}{S\arabic{equation}}

This section provides supplementary information for this publication.

\subsection{Super-Gaussian characterization of the axial diffraction profiles}

The axial diffraction profiles shown in Fig.~\ref{fig:strain_curves} of the main text were obtained by integrating the measured intensity over the selected ROI and the rocking-angle positions. The fitted function is
\begin{equation}
f(x)=A\exp\left[-\left|\frac{x-x_0}{a}\right|^P\right]+B,
\label{eq:super_gaussian}
\end{equation}
where $A$ is the amplitude, $x_0$ the centre, $a$ a scale parameter, $P$ the shape exponent and $B$ a constant background. The corresponding FWHM is
\begin{equation}
W=2a(\ln2)^{1/P}.
\label{eq:fwhm_super_gaussian}
\end{equation}

Table~\ref{tab:strain_results} lists the resulting FWHMs and shape exponents $P$ for all aperture settings. The given uncertainties are the fit uncertainties. The uncertainties for $a$  and $P$ are used with the Gaussian error propagation formula to gain the uncertainty for the FWHM.

The fitted exponents range from $P=2.13$ to $P=3.26$. For the adopted parameterization, $P=2$ corresponds to a Gaussian, while larger exponents describe a flatter central region and more rapidly decaying tails. The largest exponent is obtained at \SI{70}{\micro\metre}, showing that the profile shape varies with aperture setting as well as its width. The super-Gaussian describes the main features of the measured profiles. For the open configuration, the outer tails of the measured profile decrease more rapidly than the fitted function.

\setcounter{table}{0}
\renewcommand{\thetable}{S\arabic{table}}
\renewcommand{\theHtable}{S\arabic{table}}
\begin{table}
\caption{Parameters of the super-Gaussian fits to the ROI-integrated axial diffraction profiles shown in Fig.~\ref{fig:strain_curves} of the main text. The FWHM is expressed in units of axial strain. The uncertainties are the fit uncertainties from the $curve fit$ algorithm.}
\label{tab:strain_results}
\centering
\begin{tabular}{lcc}
\hline
gap / \SI{}{\micro\metre} & FWHM / $10^{-4}$ & $P$ \\
\hline
open & $19.33 \pm 0.12$ & $2.35 \pm 0.04$ \\
70 & $8.127 \pm 0.020$ & $3.26 \pm 0.04$ \\
40 & $4.970 \pm 0.016$ & $2.274 \pm 0.020$ \\
20 & $3.677 \pm 0.014$ & $2.13 \pm 0.03$ \\
10 & $3.500 \pm 0.019$ & $2.46 \pm 0.04$ \\
\hline
\end{tabular}
\end{table}


\subsubsection{Relation to the local moment-based widths}

The fitted FWHMs in Table~\ref{tab:strain_results} and the median local widths in Fig.~\ref{fig:strain_FWHM} of the main text characterize different aspects of the data. The former are the half-maximum widths of super-Gaussian fits to profiles summed over the ROI. The latter are Gaussian-equivalent widths derived from the second central moment of each local intensity distribution and then summarized by their mean.

For a Gaussian profile, the FWHM and the Gaussian-equivalent second-moment width coincide. This equivalence does not generally hold for the non-Gaussian profiles observed here. In addition, summing intensity over the ROI gives greater weight to brighter pixels, whereas the mean of the accepted local widths gives each pixel equal weight. The numerical values and aperture dependence of these two measures therefore need not coincide.

The distributions of COM values in Figs.~\ref{fig:intragrain_strain} and \ref{fig:intragrain_strain_blurred} provide a third characterization: the variation of estimated mean strain between image pixels. A narrow COM distribution indicates similar mean strain values within the ROI, but does not exclude strain variations within the volume sampled by an individual pixel. These distributions alone therefore do not establish that the measured local profile widths are entirely instrumental.

For completeness, the Fourier uncertainty relation used in the objective discussion can be derived for one transverse object-plane coordinate $x$ and its conjugate reciprocal coordinate $q$. With $Q_0=2\pi/d_{hkl}$, the coherent amplitude response $h(x)$ and pupil amplitude are Fourier-related through the kernel $\exp(iQ_0qx)$. Equivalently, the transverse wavevector is $\kappa=Q_0q=k\alpha$, where $k=2\pi/\lambda$ and $\alpha$ is the outgoing angular deviation. Normalize $|h|^2$ to unit integral and choose the origins so that the means of $x$ and $\kappa$ vanish. For finite second moments and vanishing boundary terms, integration by parts and the Cauchy--Schwarz inequality give
\[
\begin{aligned}
1&=-2\operatorname{Re}\int xh^*(x)h'(x)\,\mathrm{d}x\\
&\leq2\left(\int x^2|h|^2\,\mathrm{d}x\right)^{1/2}
       \left(\int|h'|^2\,\mathrm{d}x\right)^{1/2}\\
&=2\sigma_x\sigma_\kappa,
\end{aligned}
\]
where the last step uses Parseval's theorem. Hence
\begin{equation}
\sigma_x\sigma_q\geq\frac{1}{2Q_0}=\frac{d_{hkl}}{4\pi}.
\label{eq:fourier_uncertainty_si}
\end{equation}
Equivalently, $\sigma_x\sigma_\alpha\geq\lambda/(4\pi)$. These widths are true standard deviations of normalized intensity distributions. The ideal Gaussian-pupil relation in Eq.~\ref{eq-sigma_CRL}, combined with $\sigma_q=\sigma_a/(2\sin (\theta) )$, attains the minimum product. This is an optical resolution relation, not a lower bound on the statistical precision of a profile-centre estimate.

For a uniform hard slit of full normalized acceptance $\Delta q_{\rm ap}$, the ideal intensity response is proportional to $\operatorname{sinc}^2(\Delta q_{\rm ap}x/d_{hkl})$, with $\operatorname{sinc}(t)=\sin(\pi t)/(\pi t)$. Its true spatial second moment diverges. Consequently, the fitted Gaussian width used in Eq.~\ref{eq:spatial_reciprocal_tradeoff} is not the RMS width in Eq.~\ref{eq:fourier_uncertainty_si}. The slit estimate gives $\sigma_{\rm slit}\Delta q_{\rm ap}\simeq0.365d_{hkl}$, whereas the exact intensity FWHM of the sinc-squared profile obeys $W_x\Delta q_{\rm ap}=0.885893\ d_{hkl}$. The inverse-width scaling follows from the Fourier relation; the numerical coefficient depends on the pupil and width definitions.

The corresponding dislocation scaling follows by combining $q_{\rm disl}(r,\psi)=C(\psi)b/r$ with a diffraction-limited product $\sigma_x\Delta q_{\rm ap}=c\,d_{hkl}$. At a fixed number $u$ of spatial-resolution widths from the core,
\begin{equation}
\frac{q_{\rm disl}(u\sigma_x,\psi)}{\Delta q_{\rm ap}}
=\frac{C(\psi)}{uc}\frac{b}{d_{hkl}}.
\label{eq:dislocation_scaling_si}
\end{equation}
For the present slit/Gaussian-fit convention, $c\simeq0.365$. This cancellation is a scaling argument for the selected conjugate directions. The projected distortion must be nonzero, and additional blur, different pupil shapes, fixed illumination dimensions, neighbouring dislocations and photon statistics can change the observed contrast. Adjusting one slit alone does not establish complete two-dimensional image similarity.

\subsection{Analytical estimate of the reciprocal space resolution}

\citeasnoun{Poulsen2017} give the variation of the scattering vector as function of the deviation from the nominal photon energy, incident and scattered beam directions at the nominal working point, $\eta=0$ (eqs.~56, 70 and 71).
In strain units, $\vec{q}=\Delta\vec{Q}/|\vec{Q}_0|$, and in the imaging coordinate system $(\hat{\vec q}_{\mathrm{rock}'},\hat{\vec q}_{\mathrm{roll}},\hat{\vec q}_{2\theta})$ they read
\begin{align}
	q_{\mathrm{rock}'} &= -\cos(\theta)\,\Delta\zeta_v + \sin(\theta)\,\varepsilon
\\
	q_{\mathrm{roll}} &= \frac{\Delta\zeta_h - \Delta\xi_\perp}{2\sin(\theta)}
\\
	q_{2\theta} &= \frac{-\cos(2\theta)\,\Delta\zeta_v + \sin (2\theta)\,\varepsilon + \Delta\xi_\parallel}{2\sin(\theta)},
\end{align}
where $\varepsilon = \Delta E/E_0$ is the relative deviation of the photon energy from the nominal energy, $\Delta\zeta_{h,v}$ are the horizontal and vertical angular deviations from the nominal incident beam, and $\Delta\xi_{\parallel,\perp}$ are the angular deviations from the nominal scattered beam parallel and perpendicular to the scattering plane.

In a typical experiment, $\varepsilon$ follows a distribution given by the bandwidth of the incident beam ($\approx\num{1.5e-4}$ FWHM when using a Si (111) crystal monochromator, $\approx\num{e-2}$ FWHM when using a ``pink'' beam from a multilayer monochromator), $\Delta\xi_{\parallel,\perp}$ follow a distribution given by the numerical aperture of the objective lens, and $\Delta\zeta_{h,v}$ follow a distribution given by the incident beam's divergence.
To good approximation, the bandwidth and divergence distributions can be taken as independent and Gaussian, with r.m.s.\ widths $\sigma_\varepsilon$, $\sigma_{\zeta h,v}$, $\sigma_{\xi \parallel,\perp}$, related to the FWHM by $\mathrm{FWHM}=2\sqrt{2\ln 2}\,\sigma\approx 2.355\,\sigma$.
 If all inputs are Gaussian, the linear relations above give a Gaussian resolution function in $\vec q$.
Its r.m.s.\ widths along the imaging axes, which hold for any distribution shape, are (\citeasnoun{Poulsen2017}, eqs.~59, 72 and 73)
\begin{align}
	\sigma_{\mathrm{rock}'}^2
	&=
	\cos^2 (\theta)\,\sigma_{\zeta v}^2 + \sin^2 (\theta)\,\sigma_\varepsilon^2
	\label{eq:sigma_rock}
\\
	\sigma_{\mathrm{roll}}^2
	&=
	\frac{\sigma_{\zeta h}^2 + \sigma_{\xi\perp}^2}{4\sin^2 (\theta)}
\\
	\sigma_{2\theta}^2
	&=
	\frac{\cos^2 (2\theta)\,\sigma_{\zeta v}^2 + \sin^2 (2\theta)\,\sigma_\varepsilon^2 + \sigma_{\xi\parallel}^2}{4\sin^2 (\theta)}.
	\label{eq:sigma_2theta}
\end{align}
Because $\Delta\zeta_v$ and $\varepsilon$ enter both $q_{\mathrm{rock}'}$ and $q_{2\theta}$, these two components are correlated,
\begin{equation}
	\Cov(q_{\mathrm{rock}'},q_{2\theta})
	=
	\frac{\cos(\theta)\cos(2\theta)\,\sigma_{\zeta v}^2 + \sin(\theta)\sin (2\theta)\,\sigma_\varepsilon^2}{2\sin(\theta)},
	\label{eq:cov}
\end{equation}
while $q_{\mathrm{roll}}$ is uncorrelated with both.
Eqs.~\ref{eq:sigma_rock}--\ref{eq:sigma_2theta} are the marginal widths, i.e.\ the widths seen when a scan is integrated over the other two directions (e.g.\ a $2\theta$ scan integrated over the rocking angle).
A rocking scan through a point-like reflection instead samples a \emph{section} of the resolution function.
Its width along $q_{\mathrm{rock}'}$ is $\bigl[(\Sigma^{-1})_{\mathrm{rock}'\mathrm{rock}'}\bigr]^{-1/2}$, with $\Sigma$ the covariance matrix, and is narrower than $\sigma_{\mathrm{rock}'}$ whenever the correlation in eq.~\ref{eq:cov} is significant, i.e.\ for a pink beam or a strongly convergent beam.
We give both below. In this work, the 2$\theta$ scans have been integrated over the rocking direction, but not the rolling direction.
 
\subsubsection{Parameters}

The values of $\Delta\zeta_{h,v}$, $\Delta\xi_{\parallel,\perp}$ and $\varepsilon$ depend on the experimental configuration.
We consider the following cases typical for dark-field X-ray microscopy:

\begin{itemize}
\item ``Box beam'' monochromatic with CRL objective
\item ``Line beam'' monochromatic with CRL objective and 1D CRL condenser
\item ``Box beam'' pink beam with CRL objective
\item ``Box beam'' monochromatic with MLL objective
\item ``Line beam'' monochromatic with MLL objective and 1D MLL condenser
\end{itemize}

In all cases, the photon energy is set to \qty{17}{\keV} ($\lambda=\qty{0.7293}{\angstrom}$), and the scattering angle is $2\theta=\qty{17.95}{\degree}$ ($\theta=\qty{8.97}{\degree}$, $2\sin(\theta)=0.312$), corresponding to the Al (111) reflection ($d=\qty{2.338}{\angstrom}$).
Bandwidth, divergence and NA are summarized in Table~\ref{tab:analytic_parameters}.

\begin{table}
\caption{Input parameters. Gaussian distributions (CRL): FWHM; top-hat distributions (MLL): full width $W$ ($^\dagger$). The horizontal incident divergence is assumed as $\Delta \zeta_h = \qty{0.02}{mrad}$ in all cases.}
\centering
\label{tab:analytic_parameters}
\begin{tabular}{lccccc}
\hline
Case & $\varepsilon$ & $\Delta\zeta_v$ & $\mathrm{NA}_\perp$ & $\mathrm{NA}_\parallel$  \\
& & (mrad) & (mrad) & (mrad) \\
\hline
1 box, mono, CRL & \num{1.5e-4} & 0.02 & 1.11 & 1.11 \\
2 line, mono, CRL & \num{1.5e-4} & 0.44 & 1.11 & 1.11 \\
3 box, pink, CRL & \num{e-2} & 0.02 & 1.11 & 1.11 \\
4 box, mono, MLL & \num{1.5e-4} & 0.02 & 2.1$^\dagger$ & 2.4$^\dagger$ \\
5 line, mono, MLL & \num{1.5e-4} & 2.4$^\dagger$ & 2.1$^\dagger$ & 2.4$^\dagger$ \\
\hline
\end{tabular}
\end{table}

\begin{table}
\caption{FWHM of the resolution function in strain units. For $q_{\mathrm{rock}'}$ both the section (rocking scan) and the marginal width are given; for $q_{\mathrm{roll}}$ and $q_{2\theta}$ the marginal widths are given. For the MLL cases (top-hat acceptance) the widths were obtained numerically.}
\centering
\begin{tabular}{lcccc}
\hline
Case & $q_{\mathrm{rock}'}$ & $q_{\mathrm{rock}'}$ & $q_{\mathrm{roll}}$ & $q_{2\theta}$ \\
 & (section) & (marginal) & & \\
        & $\times 10^{-4}$                    & $\times 10^{-4}$                        & $\times 10^{-4}$       & $\times 10^{-4}$ \\
\hline
1 box, mono, CRL & 0.31 & 0.31 & 35 & 36 \\
2 line, mono, CRL & 4.1 & 4.3 & 35 & 38 \\
3 box, pink, CRL & 5.3 & 16 & 35 & 105 \\
4 box, mono, MLL & 0.31 & 0.31 & 67 & 77 \\
5 line, mono, MLL & 24 & 24 & 67 & 76 \\
\hline
\end{tabular}
\end{table}

\subsubsection{``Box beam'' monochromatic with CRL objective}

The bandwidth is $\varepsilon\approx\num{1.5e-4}$ for the Si (111) crystal monochromator.
The divergence of the box beam is taken as \qty{0.02}{\milli\radian} FWHM ($\qty{8.5}{\micro\radian}$ r.m.s.) in both directions: the EBS source divergence at the undulator is \qtyrange{4.7}{6.1}{\micro\radian} r.m.s.\ (without transfocator), and the 2:1 demagnification by the transfocator increases the divergence at the sample by a factor 2, i.e.\ to \qtyrange{9.4}{12.2}{\micro\radian} r.m.s.\ (\qtyrange{0.022}{0.029}{\milli\radian} FWHM). Taking the upper end increases $q_{\mathrm{rock}'}$ from \num{3.1e-5} to \num{3.7e-5} and changes nothing else.

The Be CRL objective (87 lenses, $R=\qty{50}{\micro\meter}$), at \qty{17}{\keV}, has a Gaussian angular acceptance with $\sigma_a=\qty{0.47}{\milli\radian}$ r.m.s., i.e.\ $\mathrm{NA}=2.355\,\sigma_a=\qty{1.11}{\milli\radian}$ FWHM. In the opaque-lens limit,
\begin{equation}
	\sigma_a = \frac{M}{M+1}\,\delta\sqrt{\frac{2N}{\mu R}}
\end{equation}
(\citeasnoun{Poulsen2017}, eq.~6 of \citeasnoun{LaBella2026}), with $M$ the magnification, $\delta$ the refractive index decrement, $\mu$ the linear attenuation coefficient, $N$ the number of lenslets and $R$ the radius of curvature at the apex. This is close to the \qty{1.3}{\milli\radian} FWHM quoted by \citeasnoun{staeck2026mll} and larger than the \qty{0.69}{\milli\radian} of \citeasnoun{yildirim2025} that was reported at a photon energy of \SI{19}{keV}. 

Contributions to the variance: $q_{\mathrm{roll}}$ and $q_{2\theta}$ are $>99\,\%$ determined by the objective NA.
The divergence terms are negligible, as is $\varepsilon$ in $q_{2\theta}$ ($<1\,\%$).
$q_{\mathrm{rock}'}$ is the only component independent of the NA: it is $58\,\%$ bandwidth ($\sin(\theta)\,\sigma_\varepsilon$) and $42\,\%$ vertical divergence, giving $\num{3.1e-5}$ FWHM, close to the \num{3e-5} measured by \citeasnoun{LaBella2026} and the \num{1.9e-5} of \citeasnoun{staeck2026mll} (Darwin-width limited).
Because only $q_{\mathrm{rock}'}$ depends on the divergence, the choice of $\Delta\zeta$ affects neither $q_{\mathrm{roll}}$ nor $q_{2\theta}$.
\emph{In this case, an aperture in the BFP can have a strong effect on the instrumental resolution in the $q_{\mathrm{roll}}$ and $q_{2\theta}$ directions.}

\subsubsection{``Line beam'' monochromatic with CRL objective and 1D CRL condenser}

The vertical divergence is set by the condenser, $\Delta\zeta_v=\mathrm{NA}_{\mathrm{con}}$.
For a 1D Be CRL condenser with 58 lenses, $R=\qty{100}{\micro\meter}$ and $f=\qty{741}{\milli\meter}$ at \qty{17}{\keV}, lenscalc (lenscalc.desy.de) gives $\mathrm{NA}_{\mathrm{con}}=\num{1.86e-4}$, which we take as r.m.s.: $\sigma_{\zeta v}=\qty{0.19}{\milli\radian}$, $\Delta\zeta_v=\qty{0.44}{\milli\radian}$ FWHM.

The horizontal divergence is unchanged.

$\Delta\zeta_v$ now enters $q_{\mathrm{rock}'}$ with weight $\cos(\theta)\approx1$ and dominates it ($100\,\%$ of the variance): the width grows by a factor 14 to $\num{4.3e-4}$ (marginal) or $\num{4.1e-4}$ (section), still about an order of magnitude below the NA-limited widths in the other two directions.
In $q_{2\theta}$, $\Delta\zeta_v$ contributes $12\,\%$ of the variance, increasing the width from $36$ to $38\times10^{-4}$.
$q_{\mathrm{roll}}$ is unchanged.
\emph{In this case, an aperture in the BFP can also have a strong effect on the instrumental resolution in the $q_{\mathrm{roll}}$ and $q_{2\theta}$ directions. The 12\% contribution of the incident beam's vertical divergence, however, ultimately limits the resolution. In this work, a vertical aperture of \SI{100}{\micro\metre} is placed in front of the condenser for beam conditioning, effectively reducing the condenser aperture and the beam divergence to $6.6\times10^{-5}$. This way, the incoming beam divergence is not limiting the $q_{2\theta}$ and strain resolution. For for very small BFP aperture sizes (\SIrange{10}{20}{\micro\metre}), the beam divergence might still be a limiting factor.}


\subsubsection{``Box beam'' pink beam with CRL objective}

Bandwidth $\varepsilon\approx\num{1e-2}$, same divergence and objective as in case~1.
The bandwidth now dominates both $q_{\mathrm{rock}'}$ ($100\,\%$, marginal width $\sin(\theta)\cdot\varepsilon\approx\num{16e-4}$) and $q_{2\theta}$ ($89\,\%$ of the variance; width \num{1.05e-2}, of which $\cos(\theta)\cdot\varepsilon\approx\num{0.99e-2}$ is the bandwidth term, independent of the reflection).
The latter agrees with the axial width of \num{0.0103} (experiment) and \num{0.0123} (simulation) in \citeasnoun{LaBella2026}. The values for the axial width in \citeasnoun{LaBella2026} refer to the section width, not the marginal width measured in this work. The section width is expected to be minimally smaller than the marginal width.
The section through the resolution function along $q_{\mathrm{rock}'}$ is much narrower ($\num{5.3e-4}$) than its marginal width because the bandwidth broadens the resolution function along $\vec Q_0$ rather than along $\hat{\vec q}_{\mathrm{rock}'}$. This is the quantity measured in a rocking scan: \citeasnoun{LaBella2026} find \num{3e-4}--\num{3.5e-4} experimentally and in simulation (for another reflection and a smaller NA), more than an order of magnitude worse than monochromatic.
$q_{\mathrm{roll}}$ is unchanged.
\emph{In this case, as the resolution is dominated by the bandwidth, an aperture in the BFP will have little effect on the instrumental resolution.}

\subsubsection{``Box beam'' monochromatic with MLL objective}

The MLL acceptance is essentially a top-hat function limited by the physical aperture of the lens. We take its width from the reciprocal-space measurements of \citeasnoun{staeck2026mll} on Si (220) at \qty{19}{\keV} ($2\theta=\qty{19.55}{\degree}$), $\Delta q_{\mathrm{roll}}=\num{0.0055}$ and $\Delta q_\perp=\num{0.0062}$ (FWHM $=W/(2\sin(\theta))$), i.e.\ $W=\qty{1.87}{\milli\radian}$ in the rolling and \qty{2.10}{\milli\radian} in the $2\theta$ direction.
The focal length of a diffractive lens is proportional to the photon energy, so for a fixed aperture the NA scales as $1/E$; at \qty{17}{\keV} this gives $W_\perp=1.87\cdot19/17\approx\qty{2.1}{\milli\radian}$ and $W_\parallel\approx\qty{2.4}{\milli\radian}$, about twice the CRL value.
The geometric aperture, $\qty{50}{\micro\meter}/d_1\approx\qty{3.5}{\milli\radian}$ at \qty{19}{\keV}, is larger than the measured widths. This is because the measured reciprocal scans are not top-hat functions, but rather Gaussian-shaped.

For a theoretical top-hat acceptance $q_{\mathrm{roll}}$ and $q_{2\theta}$ are top-hat functions of width $W/(2\sin(\theta))$, i.e.\ $67$ and $77\times10^{-4}$ (about twice the CRL values), and are $100\,\%$ determined by the NA.
$q_{\mathrm{rock}'}$ is unchanged from case~1, as it does not depend on the objective.
As the shape is not Gaussian, these widths are FWHM of the full distribution, obtained numerically, and not $2.355\,\sigma$.
\emph{Again, an aperture in the BFP can have a strong effect on the instrument's resolution.}

\subsubsection{``Line beam'' monochromatic with MLL objective and MLL condenser}

The condenser divergence is taken as equal to the NA of the objective in the scattering plane, a top-hat of full width $W_\parallel=\qty{2.4}{\milli\radian}$.

The large divergence dominates $q_{\mathrm{rock}'}$ ($100\,\%$): $\cos(\theta)\,W_\parallel=\num{24e-4}$, which is 76 times the case~4 value and 5.5 times the CRL line beam case. The section equals the marginal width, since conditioning on $q_{2\theta}$ does not narrow a top-hat.
For $q_{2\theta}$ the divergence contributes $47\,\%$ and the NA $52\,\%$ of the variance, and the width stays at $76\times10^{-4}$.
In this configuration the resolution function is no longer a thin disc: its thinnest direction is about a third of $q_{\mathrm{roll}}$.
\emph{As the incident beam's vertical divergence contributes almost half of the spread in $q_{2\theta}$, the effect of an aperture in the BFP $\sigma_{2\theta}$ is limited.}

\subsection{Limiting the angular acceptance of the objective}

In all cases $q_{\mathrm{roll}}$ is determined by $\sigma_{\xi\perp}$ alone, and $q_{2\theta}$ by $\sigma_{\xi\parallel}$ alone for the monochromatic box beam; the acceptance enters the model only through $\sigma_{\xi\parallel}$ and $\sigma_{\xi\perp}$.
Limiting the angular acceptance with an aperture in the back focal plane (BFP) therefore amounts to replacing $\sigma_\xi$ by the width of the truncated distribution.
A BFP position $y_B$ maps to $\Delta\xi_\perp = \cos(N\varphi)\,y_B/f_N$ (\citeasnoun{Poulsen2018}, eq.~12 of \citeasnoun{LaBella2026}), so a slit of full width $a$ accepts an angular range $W=a\cos(N\varphi)/f_N$ ($\varphi=\sqrt{T/f}$).
For a Gaussian pupil of width $\sigma_a$ truncated at $\pm W/2$, with $u=W/(2\sigma_a)$,
\begin{equation}
	\sigma_\xi^2
	=
	\sigma_a^2\left[1-\frac{2u\,\phi(u)}{2\Phi(u)-1}\right],
\end{equation}
where $\phi$ and $\Phi$ are the standard normal density and distribution function.
For $u\ll1$ this tends to the top-hat result $\sigma_\xi=W/\sqrt{12}$, which also applies to the MLL: an aperture of width $W<W_0$ in the BFP gives a top-hat acceptance of width $W$.
Numerically, $\sigma_\xi/\sigma_a=0.28$, 0.54, 0.74 and 0.88 for $u=0.5$, 1, 1.5 and 2.
The truncated distribution is no longer Gaussian, so the FWHM of the resolution function should then be obtained from the full distribution rather than from $2.355\,\sigma$.
For a pink or divergent beam the BFP position is no longer linearly related to the angle: the energy and vertical divergence terms in eq.~3 are added in quadrature to the BFP term (\citeasnoun{Poulsen2018}; eqs.~14 and 15 of \citeasnoun{LaBella2026}), and a slit in the vertical direction limits $\sigma_{\xi\parallel}$ but not the contributions from $\varepsilon$ and $\Delta\zeta_v$.

\paragraph{Conclusion.}
A BFP aperture reduces only $\sigma_\xi$, so it helps in a component only where $\sigma_\xi$ is the dominant term, and the gain saturates when $\sigma_\xi$ has fallen to the next largest term (the floors below are marginal widths with $\sigma_\xi\to0$, in units of $10^{-4}$).
(i)~$q_{\mathrm{rock}'}$ contains no NA term; it is set by $\varepsilon$ and $\Delta\zeta_v$ ($0.31$ for the box beam, $4.3$ and $24$ for the CRL and MLL line beams, $16$ for the pink beam), so an aperture cannot improve it.
(ii)~$q_{\mathrm{roll}}$ is $100\,\%$ NA-limited in all five cases, because $\Delta\zeta_h=\qty{0.02}{\milli\radian}$ is much smaller than any objective NA; an aperture reduces it from $35$ (CRL) or $67$ (MLL) to a floor of $\Delta\zeta_h/(2\sin(\theta))=0.64$, a gain of up to a factor 55 or 105.
(iii)~$q_{2\theta}$ for the monochromatic box beam (cases 1 and 4) is likewise NA-limited ($\ge99\,\%$) and can be reduced to $1.6$, set by the bandwidth term $\sin (2\theta)\,\varepsilon$ and $\Delta\zeta_v$, i.e.\ by a factor 22 (CRL) or 48 (MLL); this floor is reached at an acceptance of about \qty{0.07}{\milli\radian} full width ($\sigma_\xi\approx\qty{0.02}{\milli\radian}$).
(iv)~With a line beam the condenser divergence enters $q_{2\theta}$ and limits the gain: for the CRL condenser $q_{2\theta}$ can still be reduced from $38$ to $13$ (factor 2.8), reached at an acceptance of about \qty{0.4}{\milli\radian} FWHM, but for the MLL condenser (NA term $52\,\%$ of the variance) the floor is $73$ against $76$, i.e.\ no useful gain; there the condenser divergence, not the objective NA, dominates and has to be reduced first.
(v)~For the pink beam an aperture is useful for $q_{\mathrm{roll}}$ but not for $q_{2\theta}$: the bandwidth term $\cos(\theta)\,\varepsilon\approx\num{e-2}$ contributes $89\,\%$ of the variance and dominates the NA term (floor $99$ against $105$).
The aperture is thus most useful for the monochromatic box beam, in particular with the MLL objective whose NA is about twice that of the CRL, and for $q_{\mathrm{roll}}$ in every configuration.
Closing it further than the floors above gives no resolution gain, while reducing the intensity and the diffraction-limited spatial resolution (which scales as $1/\mathrm{NA}$).

\referencelist[references]


@article{staeck2026mll,
    author = {Staeck, S. and Yildirim, C. and Rodriguez-Lamas, R. and Moreau, S. and Dufrane, T. and Detlefs, C. and Gellert, N. and Gayoso Padula, A. and Poulsen, H. F.},
    title = {Multilayer Laue lenses for enhanced spatial resolution in dark-field x-ray microscopy},
    journal = {Applied Physics Letters},
    volume = {129},
    number = {16},
    pages = {161905},
    year = {2026},
    month = {10},
    issn = {0003-6951},
    doi = {10.1063/5.0343892},
    url = {https://doi.org/10.1063/5.0343892},
    eprint = {https://pubs.aip.org/aip/apl/article-pdf/doi/10.1063/5.0343892/21179745/161905_1_5.0343892.pdf},
}

@article{Wirtensohn2024,
  title     = {Nanoscale dark-field imaging in full-field transmission X-ray microscopy},
  author    = {Wirtensohn, S. and Qi, P. and David, C. and Herzen, J. and Greving, I. and Flenner, S.},
  journal   = {Optica},
  volume    = {11},
  number    = {},
  pages     = {852--859},
  year      = {2024},
  doi       = {10.1364/OPTICA.524812}
}

@inproceedings{pelaez2026benchmarking,
  title={Benchmarking Multimodal Diffraction Imaging Techniques for 3D Grain Morphology},
  author={Pel{\'a}ez, L Puertas and Shukla, A and Lesage, L and Sanna, V and Sarkis, M and Ludwig, W and Yildirim, C},
  booktitle={IOP Conference Series: Materials Science and Engineering},
  volume={1350},
  number={1},
  pages={012037},
  year={2026},
  organization={IOP Publishing}
}

@inproceedings{yildirim2026pink,
  title={Pink Beam Magnified Topo-Tomography},
  author={Y{\i}ld{\i}r{\i}m, C and Ludwig, W and Shukla, A and Pel{\'a}ez, L Puertas},
  booktitle={IOP Conference Series: Materials Science and Engineering},
  volume={1350},
  number={1},
  pages={012051},
  year={2026},
  organization={IOP Publishing}
}

@article{Wirtensohn2026,
  title     = {Directional dark field for nanoscale full-field transmission X-ray microscopy},
  author    = {Wirtensohn, S.},
  journal   = {Light Sci Appl},
  volume    = {15},
  number    = {223},
  pages     = {--},
  year      = {2026},
  doi       = {10.1038/s41377-026-02263-z}
}

@article{Takeuchi2021,
  author  = {Takeuchi, Akihisa and Uesugi, Kentaro and
             Uesugi, Masayuki and Toda, Hiroyuki and
             Hirayama, Kyosuke and Shimizu, Kazuyuki and
             Matsuo, Koichi and Nakamura, Takashi},
  title   = {High-energy x-ray nanotomography introducing an
             apodization {Fresnel} zone plate objective lens},
  journal = {Review of Scientific Instruments},
  volume  = {92},
  number  = {2},
  pages   = {023701},
  year    = {2021},
  doi     = {10.1063/5.0020293}
}

@article{schmahl1994phase,
  title     = {Phase contrast X-ray microscopy studies},
  author    = {Schmahl, G. and Rudolph, D. and Schneider, G. and Guttmann, P. and Niemann, B.},
  journal   = {Optik},
  volume    = {97},
  number    = {4},
  pages     = {181--182},
  year      = {1994}
}

@article{andrews2010transmission,
  title     = {Transmission X-ray microscopy for full-field nano-imaging},
  author    = {Andrews, Joy C. and Almeida, Edward and Brennan, Sean and Pianetta, Piero and Werner, Peter and Ostermann, Markus and Bertilson, Max},
  journal   = {Microscopy and Microanalysis},
  volume    = {16},
  number    = {3},
  pages     = {327--336},
  year      = {2010},
  publisher = {Cambridge University Press},
  doi       = {10.1017/S143192761000009X}
}

@article{schneider1998cryo,
  title     = {Cryo X-ray microscopy with high spatial resolution in amplitude and phase contrast},
  author    = {Schneider, Gerd},
  journal   = {Ultramicroscopy},
  volume    = {75},
  number    = {2},
  pages     = {85--104},
  year      = {1998},
  publisher = {Elsevier},
  doi       = {10.1016/S0304-3991(98)00052-1}
}

@Article{Gursoy2025,
  author    = {Gürsoy and K.A. Yay and E. Kisiel and M.  Wojcik and D. Sheyfer and A. Last and M. Highland and I.R. Fisher and S. Hruszkewycz and Z. Islam},
  title     = {Dark-field X-ray microscopy with structured illumination for three-dimensional imaging},
  journal   = {Commun. Phys.},
  year      = {2025},
  volume    = {8},
  pages     = {34},
  doi       = {10.1038/s42005-025-01952-2},
}

@Article{Ou2014,
  author    = { Xiaoze Ou and Guoan Zheng and Changhuei Yang},
  title     = {Embedded pupil function recovery for Fourier ptychographic microscopy},
  journal   = {Optics Express},
  year      = {2014},
  volume    = {22},
  pages     = {4960-4972},
  doi       = {10.1364/OE.22.004960},
}

@Article{Holstad2023,
  author    = {T. S. Holstad and L. E. Dresselhaus-Marais and T. M. Ræder and B. Kozioziemski and T. vanDriel and M. Seaberg and E. Folsom and J. H. Eggert and E. B. Knudsen and M. M. Nielsen and H. Simons and K. Haldrup and H. F. Poulsen},
  title     = {Real-time imaging of acoustic waves in bulk materials with X-ray microscopy},
  journal   = {PNAS},
  year      = {2023},
  volume    = {120},
  pages     = {e2307049120},
  doi       = {10.1073/pnas.2307049120},
}

@Article{Ershov2013,
  author    = {Ershov, P. and Kuznetsov, S. and Snigireva, I. and Yunkin, V. and Goikhman, A. and Snigirev, A.},
  title     = {},
  journal   = {J. Appl. Cryst.},
  year      = {2013},
  volume    = {46},
  pages     = {1475–1480},
  doi       = {},
}

@Article{Byelov2013,
  author    = {Dmytro V. Byelov and Janne-Mieke Meijer and Irina Snigirev and  Anatoly Snigirev and Laura Rossi and Esther van den Pol and Anke Kuijk and Albert Philipse and Arnout Imhof and Alfons van Blaaderenand Gert Jan Vroege and Andrei V. Petukhova},
  title     = {In-situ hard x-ray microscopy of self-assembly in colloidal suspensions},
  journal   = {RSC Adv.},
  year      = {2013},
  volume    = {3},
  pages     = {15670-15677},
  doi       = {10.1039/c3ra41223g},
}

@Article{Dresselhaus2023,
  author    = {Leora E. Dresselhaus-Marais and  Bernard Kozioziemski and  Theodor S. Holstad and  Trygve Magnus Ræder and  Matthew Seaberg and  Daewoong Nam and  Sangsoo Kim and  Sean Breckling and  Sungwook Choi and  Matthieu Chollet and  Philip K. Cook and  Eric Folsom and  Eric Galtier and  Arnulfo Gonzalez and  Tais Gorkhover and  Serge Guillet and  Kristoffer Haldrup and  Marylesa Howard and  Kento Katagiri and  Seonghan Kim and  Sunam Kim and  Sungwon Kim and  Hyunjung Kim and  Erik Bergbäck Knudsen and  Stephan Kuschel and  Hae Ja Lee and  Chuanlong Lin and  R. Stewart McWilliams and  Bob Nagler and  Martin Meedom Nielsen and  Norimasa Ozaki and  Dayeeta Pal and  Ricardo Pablo Pedro and  Alison M. Saunders and  Frank Schoofs and  Toshimori Sekine and  Hugh Simons and  Tim van Driel and  Bihan Wang and  Wenge Yang and  Can Yildirim and  Henning Friis Poulsen and Jon H. Eggert},
  title     = {Simultaneous bright- and dark-field X-ray
microscopy at X-ray free electron lasers},
  journal   = {Sci. Rep.},
  year      = {2023},
  volume    = {13},
  pages     = {17573},
  doi       = {0.1038/s41598-023-35526-5},
}

@Article{Zhou2025,
  author    = {Tao Zhou and Alexandre Reinhardt and Marie Bousquet and Joel Eymery and Steven Leake and Martin V. Holt and Paul G. Evans and Tobias Schülli},
  title     = {High-resolution high-throughput spatiotemporal strain imaging reveals loss mechanisms in a surface acoustic wave device},
  journal   = {Nat Commun.},
  year      = {2025},
  volume    = {16},
  pages     = {2822},
  doi       = {10.1038/s41467-025-57814-6},
}

@article{Yildirim2025,
  title = {3D/4D imaging of complex and deformed microstructures with pink-beam dark field X-ray microscopy},
  volume = {6},
  ISSN = {2662-4443},
  nourl = {http://dx.doi.org/10.1038/s43246-025-00926-9},
  DOI = {10.1038/s43246-025-00926-9},
  number = {1},
  journal = {Communications Materials},
  publisher = {Springer Science and Business Media LLC},
  author = {Yildirim,  Can and Shukla,  Aditya and Zhang,  Yubin and Mavrikakis,  Nikolas and Lesage,  Louis and Sanna,  Virginia and Sarkis,  Marilyn and Li,  Yaozhu and La Bella,  Michela and Detlefs,  Carsten and Poulsen,  Henning Friis},
  year = {2025},
  month = Aug 
}

@article{Shukla2026,
  author  = {Shukla, A. and Yildirim, C. and Ball, J. D. and others},
  title   = {Bridging grain mapping and dark field {X}-ray microscopy for multiscale diffraction imaging},
  journal = {Scientific Reports},
  volume  = {16},
  pages   = {36913},
  year    = {2026},
  doi     = {10.1038/s41598-026-65453-0}
}

@Article{Pedersen2018c,
  author    = {Anders Filsøe Pedersen and Hugh Simons and Carsten Detlefs and Henning Friis Poulsen},
  title     = {The fractional Fourier transform as a simulation tool for lens-based X-ray microscopy},
  journal   = {J. Synchrotron Rad.},
  year      = {2018},
  volume    = {25},
  pages     = {717-728},
  doi       = {10.1107/S1600577518003028},
}

@Article{Carlsen2022,
  author    = {Mads Carlsen and Trygve M Ræder and Can Yildirim and Raquel Rodriguez-Lamas and Carsten Detlefs and Hugh Simons},
  title     = {Fourier ptychographic dark field x-ray microscopy},
  journal   = {Optics Express},
  year      = {2022},
  volume    = {30},
  pages     = {2949-2962},
  doi       = {10.1364/OE.447657},
}

@Article{Simons2015,
  author    = {H. Simons and A. King and W. Ludwig and C. Detlefs and W. Pantleon and S. Schmidt and F. St{\"o}hr and I. Snigireva and A. Snigirev and H. F. Poulsen},
  title     = {Dark field x-ray microscopy for multiscale structural characterization},
  journal   = {Nat. Commun.},
  year      = {2015},
  volume    = {6},
  pages     = {6098},
  doi       = {10.1038/ncomms7098},
}

@Article{Poulsen2017,
  author  = {Henning Friis Poulsen and Anders Clemen Jakobsen and Hugh Simons and Sonja Rosenlund Ahl and Philip K. Cook and Carsten Detlefs},
  title   = {X-ray diffraction microscopy based on refractive optics},
  journal = {J. Appl. Cryst.},
  year    = {2017},
  volume  = {50},
  pages   = {1441},
  doi     = {10.1107/S1600576717011037},
}

@article{Yildirim2023ExtensiveAluminum,
    title = {{Extensive 3D mapping of dislocation structures in bulk aluminum}},
    year = {2023},
    journal = {Sci. Rep. },
    author = {Yildirim, Can and Poulsen, Henning F. and Winther, Grethe and Detlefs, Carsten and Huang, Pin H. and Dresselhaus-Marais, Leora E.},
    number = {1},
    month = {3},
    pages = {1--11},
    volume = {13},
    publisher = {Nature Publishing Group},
    url = {https://www.nature.com/articles/s41598-023-30767-w},
    isbn = {0123456789},
    doi = {10.1038/s41598-023-30767-w},
    issn = {2045-2322},
    pmid = {36882517}
}

@article{Isern2025,
      title={The {ESRF} dark-field x-ray microscope at {ID03}}, 
      author={H. Isern and T. Brochard and T. Dufrane and P. Brumund and E. Papillon and D. Scortani and R. Hino and C. Yildirim and Rodriguez Lamas, R. and Y. Li and M. Sarkis and C. Detlefs},
      year={2025},
      journal={J. Phys. Conf. Ser.},
      volume={3010},
      pages={012163},
      doi={10.1088/1742-6596/3010/1/012163}
}

@book{Reimer1997,
    title = {Transmission Electron Microscopy: Physics of Image Formation and Microanalysis},
    year = {1997},
    author = {Reimer, L},
    publisher = {Sringer},
    isbn = {}
}

@article{Poulsen2021,
author = "Poulsen, H. F. and Dresselhaus-Marais, L. E. and Carlsen, M. A. and De
tlefs, C. and Winther, G.",
title = "{Geometrical-optics formalism to model contrast in dark-field X-ray mic
roscopy}",
journal = "Journal of Applied Crystallography",
year = "2021",
volume = "54",
number = "6",
pages = "",
month = "Dec",
doi = {10.1107/S1600576721007287},
nourl = {https://doi.org/10.1107/S1600576721007287},
}

@Article{Kutsal2019,
  shortauthor  = {M. Kutsal and others},
  author  = {M. Kutsal and P. Bernard and G. Berruyer and P. K. Cook and R. Hino and A. C. Jakobsen and W. Ludwig and J. Ormstrup and T. Roth and H. Simons and K. Smets and J. X. Sierra and J. Wade and P. Wattecamps and C. Yildirim and H. F. Poulsen and C. Detlefs},
  title   = {The ESRF dark-field x-ray microscope at ID06},
  journal = {IOP Conf. Series: Mat. Sci. Eng.},
  year    = {2019},
  volume  = {580},
  pages   = {012007},
  doi = {10.1088/1757-899X/580/1/012007},
}

@Article{Jakobsen2019,
  author  = {A. C. Jakobsen and H. Simons and W. Ludwig and C. Yildirim and H. Leemreize and L. Porz and C. Detlefs and H. F. Poulsen},
  title   = {Mapping of individual dislocations with dark-field X-ray microscopy},
  journal = {J. Appl. Cryst.},
  year    = {2019},
  volume  = {52},
  pages   = {122},
  doi     = {10.1107/S1600576718017302},
}

@article{schultheiss2021,
  title     = {Quantitative mapping of nanotwin variants in the bulk},
  author    = {Schulthei{\ss}, Jan and Porz, Lukas and Kodumudi Venkataraman, Lalitha and H{\"o}fling, Marion and Yildirim, Can and Cook, Phil and Detlefs, Carsten and Gorfman, Sem{\"e}n and R{\"o}del, J{\"u}rgen and Simons, Hugh},
  journal   = {Scripta Materialia},
  volume    = {199},
  pages     = {113878},
  year      = {2021},
  publisher = {Elsevier},
  doi       = {10.1016/j.scriptamat.2021.113878}
}

@Article{Simons2019,
  author  = {Hugh Simons and Anders Clemen Jakobsen and Sonja Rosenlund Ahl and Henning Friis Poulsen and Wolfgang Pantleon and Ying-Hao Chu and Carsten Detlefs and Nagarajan Valanoor},
  title   = {Nondestructive Mapping of Long-Range Dislocation Strain Fields in an Epitaxial Complex Metal Oxide},
  journal = {Nano Lett.},
  year    = {2019},
  volume  = {19},
  pages   = {1445--1450},
  doi = {10.1021/acs.nanolett.8b03839},
}

@Article{Falch2016,
  author  = {Falch, K.V. and Detlefs, C. and DiMichiel, M. and Snigireva, I. and Snigirev, A. and Mathiesen, R.H.},
  title   = {Correcting lateral chromatic aberrations in non-monochromatic X-ray microscopy},
  journal = {Appl. Phys. Lett.},
  year    = {2016},
  volume  = {109},
  pages   = {054103},
}

@Article{Poulsen2018,
  author  = {H. F. Poulsen and P. K. Cook and H. Leemreize and A. F. Pedersen and C. Yildirim and M. Kutsal and A. C. Jakobsen and J. X. Trujillo and J. Ormstrup and C. Detlefs},
  title   = {Reciprocal space mapping and strain scanning using {X}-ray diffraction microscopy},
  journal = {J. Appl. Crystallogr.},
  year    = {2018},
  volume  = {51},
  pages   = {1428--1436},
  doi     = {10.1107/s1600576718011378},
}

@Book{Williams1996,
   author    = {D.B. Williams and C.B. Carter},
   title     = {Transmission Electron Microscopy},
  publisher = {Plenum Press},
  year      = {1996}
}

@Article{Bosak2010,
  author    = {Alexey Bosak and Irina Snigireva and Kirill S. Napolskii and Anatoly Snigirev},
  title     = {High-Resolution Transmission X-ray Microscopy: A New Tool for Mesoscopic Materials},
  journal   = {Advance Mater.},
  year      = {2010},
  volume    = {22},
  number    = {30},
  pages     = {3256--3259},
  month     = {jun},
  doi       = {10.1002/adma.201000173},
  publisher = {Wiley-Blackwell},
}

@article{Henningsson2026risoe,
  title = {Multi-peak diffraction analysis for enhanced orientation mapping in dark-field X-ray microscopy of deformed metals using Darling},
  volume = {1350},
  ISSN = {1757-899X},
  nourl = {http://dx.doi.org/10.1088/1757-899X/1350/1/012013},
  DOI = {10.1088/1757-899x/1350/1/012013},
  number = {1},
  journal = {IOP Conference Series: Materials Science and Engineering},
  publisher = {IOP Publishing},
  author = {Henningsson,  A and Frankus,  F T and Cretton,  A A William and Shukla,  A and Padula,  A G and Bella,  M L and Haack,  J and Staeck,  S and Poulsen,  H F and Winther,  G},
  year = {2026},
  month = Aug,
  pages = {012013}
}

@article{Shukla2026risoe,
  title = {Direct Visualization,  Segmentation and Quantification of Dislocation Cells in Cold-Rolled Fe-3% Si using Dark-Field X-ray Microscopy},
  volume = {1350},
  ISSN = {1757-899X},
  nourl = {http://dx.doi.org/10.1088/1757-899X/1350/1/012042},
  DOI = {10.1088/1757-899x/1350/1/012042},
  number = {1},
  journal = {IOP Conference Series: Materials Science and Engineering},
  publisher = {IOP Publishing},
  author = {Shukla,  A and Henningsson,  A and Haack,  J and Cretton,  A A W and Yildirim,  C},
  year = {2026},
  month = Aug,
  pages = {012042}
}

@article{LaBella2026,
  title = {Quantifying resolution in pink-beam dark-field X-ray microscopy: experiments and simulations},
  volume = {59},
  ISSN = {1600-5767},
  url = {http://dx.doi.org/10.1107/S1600576726005200},
  DOI = {10.1107/s1600576726005200},
  number = {4},
  journal = {Journal of Applied Crystallography},
  publisher = {International Union of Crystallography (IUCr)},
  author = {La Bella,  M. and Poulsen,  H. F. and Staeck,  S. and Henningsson,  N. A. and Kabukcuoglu,  M. P. and Detlefs,  C. and Yildirim,  C.},
  year = {2026},
  month = July,
  pages = {1139–1152}
}
\end{document}